\documentclass{nature}
\usepackage{subfig}
\usepackage[colorlinks=true,allcolors=blue]{hyperref}
\usepackage[colorinlistoftodos]{todonotes}
\usepackage{float}
\usepackage{lineno}
\usepackage{color}
\usepackage{graphicx,dblfloatfix}
\usepackage[labelfont=bf]{caption}
\DeclareCaptionLabelSeparator{bar}{\textbar}

\DeclareCaptionFont{compact}{%
  \footnotesize
  \selectfont
}

\usepackage{amsmath}
\usepackage{amssymb}
\usepackage{chapterbib}
\newcommand{\ket}[1]{\lvert #1\rangle}
\newcommand{\um}{\,\mu\mathrm{m}}
\newcommand{\SIsec}[1]{Supplementary Information~#1}

\newcommand{\SIfig}[1]{Supplementary Fig.~#1}

\definecolor{RevisionBlue}{RGB}{21,76,170}

\usepackage[normalem]{ulem}
\definecolor{RevisionStrike}{RGB}{200,16,32}

\title{Optical crystal-field theory: Overcoming the birefringence barrier to three-dimensional laser nanolithography in anisotropic crystals}

\author{Zhan-Qi Qin$^{1,\dagger}$, Zhen-Ze Li$^{2,\dagger,*}$, Ze-Zheng Li$^{2,\dagger}$, Run-Ze Guan$^{1}$, Kun-Peng Chen$^{2}$, Wei Gong$^{1}$, Na Chen$^{3}$, Hai Hu$^{3}$, Shu-Lang Lin$^{1}$, Qi-Dai Chen$^{1,*}$, Lei Wang$^{1,*}$, Hong-Bo Sun$^{2,*}$}

\begin{document}

\maketitle

\begin{affiliations}
 \item State Key Laboratory of Integrated Optoelectronics, College of Electronic Science and Engineering, Jilin University, Changchun 130012, China
 \item State Key Laboratory of Precision Measurement Technology and Instruments, Department of Precision Instrument,
 Tsinghua University, Beijing
100084, China
 \item Laboratory of Nanophotonic Materials and Devices, Laboratory of Standardization and Measurement for Nanotechnology, National Centre for Nanoscience and Technology, Beijing 100190, China.

 \item[$^\dagger$] These authors contributed equally to this work

 \item[$^*$] Corresponding authors:\\
  Zhen-Ze Li: zhenze\_lee@163.com\\
  Qi-Dai Chen:
  chenqd@jlu.edu.cn\\
  Lei Wang:
  leiwang1987@jlu.edu.cn\\
  Hong-Bo Sun: hbsun@tsinghua.edu.cn

\end{affiliations}

\clearpage

\begin{abstract}
Ultrafast laser writing enables three-dimensional (3D) integrated photonics inside transparent materials, yet birefringence in nonlinear and electro-optic crystals can cause severe focal splitting and limit high-precision writing to shallow depths. Inspired by quantum chemistry, we introduce an optical crystal-field theory that unifies the physical origin and correction of focal distortion in anisotropic crystals. As rotational symmetry is reduced to the point
group shared by the crystal and the focusing system, optical multipoles undergo degeneracy lifting and hybridization analogous to those of atomic orbitals in a crystal field. The same crystal-field coupling that distorts the focus also defines hybrid input eigenstates whose selective excitation suppresses mode conversion. Deriving the required polarization and phase profiles reveals a depth-independent geometric-phase aberration reflecting the topology of the eigenpolarization field and a dynamical-phase aberration proportional to depth.
We thus restore a single solid focus in arbitrarily oriented uniaxial and biaxial crystals, enabling millimetre-deep laser writing and axial feature sizes down to $80\,\mathrm{nm}$. We fabricate large-scale 3D nonlinear quasicrystals and volume holograms, along with a low-loss, watt-level waveguide in periodically poled lithium niobate delivering $44.7\%$ absolute second-harmonic conversion efficiency under $1550~\mathrm{nm}$ continuous-wave pumping. Our work introduces a symmetry-based perspective for controlling optical fields in anisotropic media and opens a new route towards compact crystal photonics.
\end{abstract}

\newpage

\noindent Functional crystals lie at the heart of modern
optoelectronics, with applications ranging from
nonlinear frequency conversion\cite{Zhang2026VUV,Chen2024AdaptedPoling}
and electro-optic modulation\cite{Wang2018Integrated}
to the generation of entangled photons\cite{Li2020MetalensQuantum,Yesharim2023QuantumHolography}. Recent advances in ultrafast laser direct writing\cite{Gattass2008Micromachining,Sugioka2014Ultrafast,malinauskas2016ultrafast} are now extending crystal-based photonic integration
beyond planar architectures into three dimensions.
By locally engineering the refractive index and nonlinear susceptibility within bulk
crystals, this technique enables 3D optical routing
through embedded waveguides\cite{Li2022FemtosecondWaveguides,tokel2017chip,Chen2024YAG,li2023nanoscale}, optical isolation\cite{Lapointe2025FaradayIsolator}, and simultaneous control of phase matching and
wavefront shaping in nonlinear photonic
structures\cite{Chen2021QPM,Wei2018NPC,xu2018three}.

To achieve higher integration densities in 3D photonics, researchers have long sought precise control over the size and position of individual laser-written voxels throughout the crystal volume\cite{Rodenas2019,Liu2021Hybrid,li2024super,chambonneau2026extreme}. However, intrinsic optical anisotropy has hindered efforts to write nanoscale features deep inside functional crystals (for example, axial feature sizes $<100\,\mathrm{nm}$ at depths of several hundred micrometres). According to Neumann's principle\cite{Klapper2006PointGroup}, the same crystal symmetry that permits second-order optical nonlinearities\cite{Psilodimitrakopoulos2018Armchair} and the linear electro-optic effect also constrains the linear dielectric tensor, whose anisotropy gives rise to birefringence.
In crystals such as $\mathrm{LiNbO}_3$ (LN) and
$\mathrm{KTiOPO}_4$ (KTP), birefringence can severely
distort the focal field and even split a single focus
into multiple spatially separated subfoci (Extended Data Fig.~\ref{fig:ED1}), imposing a persistent trade-off between writing precision and depth. As a result, state-of-the-art 3D photonic
structures demonstrated in anisotropic functional crystals to date often span
only tens of micrometres along the writing
axis\cite{Wei2018NPC,Chen2021QPM,Xu2022}, constraining the design
freedom and scalability of 3D photonic devices\cite{Wei2019BeamShaping,Liu2023HighlyEfficient3D}.

Despite more than two decades of research
on birefringence-induced focal distortion\cite{Stallinga2004,Zhou2009AxialBirefringence,Karpinski2016LaserWriting,wang2026single,Xu2022}, its general correction remains an open problem.
In a homogeneous crystal, plane waves with distinct
transverse wavevectors propagate independently\cite{McLeod2014VectorFourier,Aita2024Propagation},
but the angular dependence of eigenpolarizations
and propagation constants can couple the optical
modes they collectively form, giving rise to intricate
interference patterns under tight focusing conditions. Meanwhile, the combined polarization and angular dependence of these aberrations generally precludes their full correction by conventional scalar adaptive optics\cite{Salter2019AO,Cumming2011AdaptiveAberration}. Recently, vectorial adaptive optics has enabled closed-loop correction of polarization and phase aberrations in biological samples\cite{He2023}, while aberration precompensation has been explored for highly symmetric crystal configurations\cite{Ye2024TightFocusing,Matsumoto2026DoubleFocusing}. Yet a simple, unified physical picture linking optical mode coupling to the analytical construction of corrective incident fields across crystal symmetries and orientations is still lacking.

An instructive analogy comes from crystal-field
theory in quantum chemistry.
The rotational symmetry of a free transition-metal
ion protects the fivefold degeneracy of its $d$ orbitals. In a crystal, the anisotropic electrostatic potential generated by the surrounding ligands lowers this symmetry, lifting orbital degeneracies and allowing orbitals of the same symmetry to mix\cite{Pavarini2012}. We bring this perspective to optics by considering
the symmetry of the entire vector field formed by
interference across the angular spectrum of a
tightly focused beam.
In this picture, the vector multipole modes that
form a complete basis for the focal field in an
isotropic reference medium can be regarded as
\emph{optical orbitals}. The point group shared by the crystal and the focusing system governs their excitation and coupling. The resulting \textbf{optical crystal-field theory} attributes focal distortion and splitting in anisotropic crystals to the lifting of degeneracy between optical orbitals of different symmetries and the hybridization of those of the same symmetry.

We find that the crystal-field coupling
that distorts the focus also defines hybrid
eigenstates whose selective excitation suppresses
mode conversion. Constructing these eigenstates further reveals a depth-independent geometric-phase aberration governed by the eigenpolarization distribution across the angular spectrum, in addition to the conventional dynamical-phase aberration that accumulates linearly with depth. The presence of this geometric phase generally
necessitates joint control of polarization and
phase to restore a single solid focus.
Guided by this principle, we overcome focal
distortion and splitting in arbitrarily oriented
uniaxial and biaxial crystals. This enables three-dimensional patterning of the
refractive index and second-order nonlinear
susceptibility in functional crystals such as LN
with an unprecedented combination of writing
precision and depth, laying the foundation for
high-density 3D photonic integration in bulk crystals.

\subsection{Symmetry constraints on optical focusing in crystals}
\begin{figure}[!tb]
\centering
\includegraphics[width=0.69\textwidth]{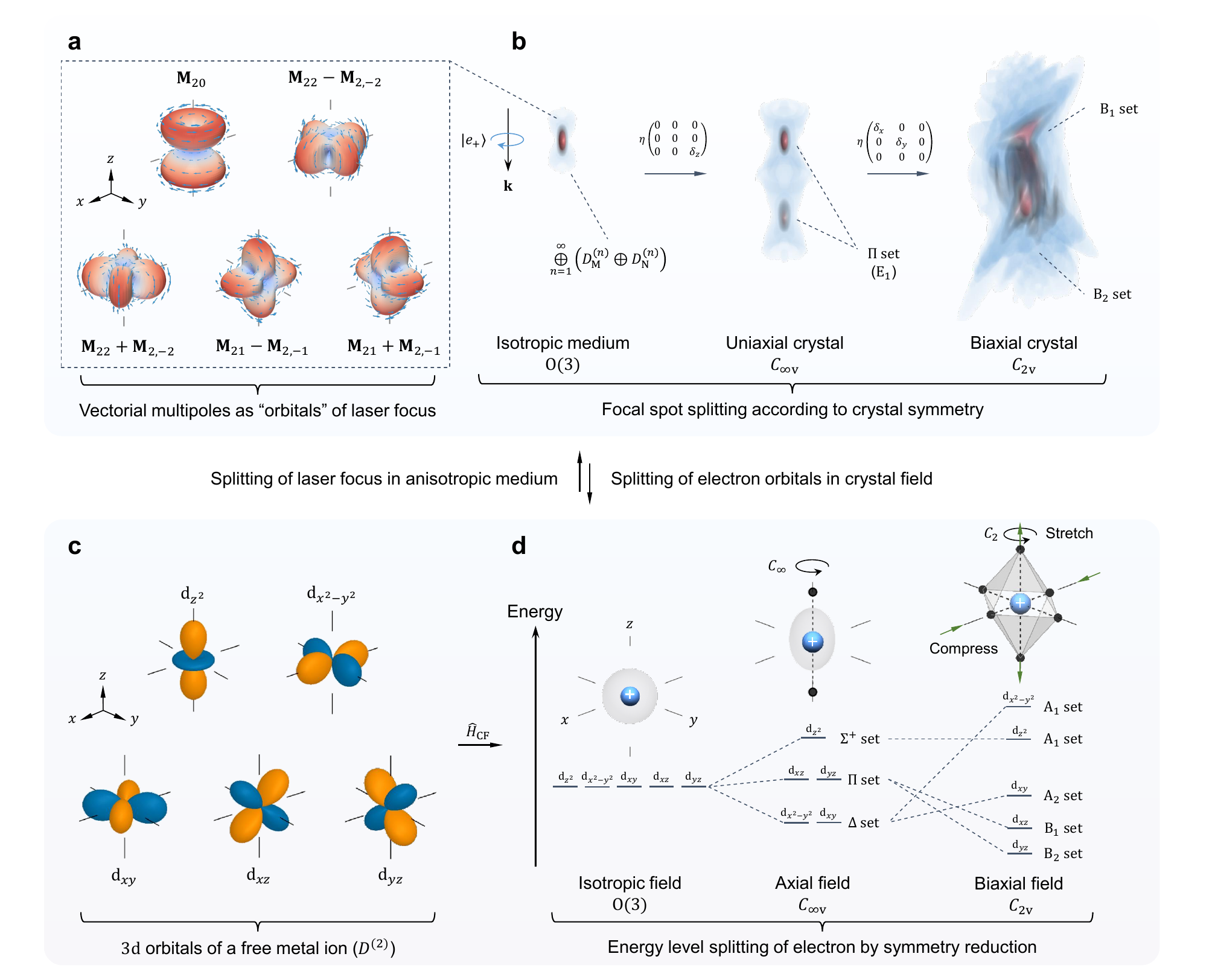}
\vspace{-0cm}
\caption{
\textbf{Effects of the optical crystal field on focused light and their chemical analogue.}
\textbf{a} Five magnetic quadrupole modes centred at the geometrical focus. The real basis comprises $\mathbf M_{20}$ and the cosine and sine modes formed from the pairs $\mathbf M_{2,\pm1}$ and $\mathbf M_{2,\pm2}$. Normalization factors and overall phase factors are omitted.
\textbf{b} Focal fields of a circularly polarized beam for different forms of dielectric anisotropy. $\mathrm O(3)$ denotes the symmetry group of the wave operator in the isotropic reference medium. When a uniaxial dielectric perturbation $\eta\operatorname{diag}(0,0,\delta_z)$ is introduced
along the $z$-axis, the focusing system retains
$C_{\infty\mathrm v}$ symmetry and the focal field belongs to the $\mathrm E_1$ ($\Pi$) channel. Additional transverse anisotropy $\eta\operatorname{diag}(\delta_x,\delta_y,0)$ lowers the symmetry to $C_{2\mathrm v}$, under which $\mathrm E_1$ reduces to $\mathrm B_1\oplus\mathrm B_2$. The two orthogonal linear polarization components then exhibit distinct focal-field distributions. In $C_{2\mathrm v}$, $\mathrm A$ (even) and $\mathrm B$ (odd) indicate parity under a rotation by $\pi$ about the $z$-axis, whereas the subscripts $1$ (even) and $2$ (odd) indicate parity under reflection in the $xz$ plane.
\textbf{c} The five degenerate $3\mathrm d$ orbitals of a free metal ion transform under rotations in the same way as the magnetic quadrupole modes in \textbf{a}.
\textbf{d} Schematic of energy-level splitting and orbital hybridization in axially symmetric and biaxial ligand fields. For comparison with the optical system, the orbitals are classified according to the $C_{\infty\mathrm v}$ and $C_{2\mathrm v}$ subgroups, respectively. In an axially symmetric field, the five orbitals fall into three groups, $\Sigma^+$ ($\mathrm A_1$), $\Pi$ ($\mathrm E_1$) and $\Delta$ ($\mathrm E_2$). Under $C_{2\mathrm v}$ symmetry, both doublets can split further. The $\mathrm d_{z^2}$ and $\mathrm d_{x^2-y^2}$ orbitals form two equivalent copies of $\mathrm A_1$, allowing orbital hybridization\cite{Pavarini2012}.
}
\label{fig:1}
\end{figure}

Drawing on crystal field theory in coordination chemistry, we analyse the effects of dielectric anisotropy on the focal field (Fig.~\ref{fig:1}, \SIsec{1.1, 1.2}). For a homogeneous, lossless, non-magnetic crystal, we decompose the relative permittivity tensor into an isotropic background and an anisotropic perturbation, $\boldsymbol{\varepsilon}=\varepsilon_{\mathrm b}\mathbf I_3+\eta\,\Delta\boldsymbol{\varepsilon}$. The monochromatic vector wave equation then takes the form
\begin{equation}
\left(\nabla\times\nabla\times{}-k_0^2\varepsilon_{\mathrm b}\right)\mathbf E
=k_0^2\,\eta\Delta\boldsymbol\varepsilon\,\mathbf E,
\label{eq:wave}
\end{equation}
where $k_0$ is the vacuum wavenumber, $\varepsilon_{\mathrm b}$ is the relative permittivity of the isotropic background and $\eta$ is a dimensionless parameter that tracks the order of perturbation. In analogy with orbital mixing in a ligand field, dielectric anisotropy $\eta\Delta\boldsymbol{\varepsilon}$ can couple distinct optical modes of the isotropic reference medium. We refer to this interaction as the \textbf{optical crystal field}.

To identify symmetry-allowed couplings in the optical crystal field, we choose a mode basis with well-defined symmetry. The wave operator for an isotropic reference medium remains invariant under arbitrary three-dimensional rotations and spatial inversion, exhibiting $\mathrm{O}(3)$ symmetry. Consequently—much like using atomic orbitals with definite orbital angular momentum as a basis for chemical crystal fields—we expand the reference focal field, centred at the geometrical focus, into magnetic multipole modes $\mathbf M_{nm}$ and electric multipole modes $\mathbf N_{nm}$, each characterized by a specific total angular momentum quantum number $n$ and its projection $m$ along the focal axis (\SIsec{1.2, 2.2}). For a fixed $n$, the $2n+1$ modes in each family transform according to the irreducible representation $D^{(n)}$ of the rotational subgroup $\mathrm{SO}(3)$. For instance, the five magnetic quadrupole modes $\mathbf M_{2m}$—analogous to the five $3\mathrm d$ orbitals of a free metal ion—all transform according to $D^{(2)}$ (Fig.~\ref{fig:1}\textbf{a}, \textbf{c}). Since the two families of multipole modes possess opposite parities under spatial inversion, they correspond to two inequivalent irreducible representations of $\mathrm{O}(3)$, denoted as $D_{\mathrm M}^{(n)}$ and $D_{\mathrm N}^{(n)}$. 

The point group $G$ shared by the objective,
the aperture and the crystal dielectric tensor
constrains how the optical crystal field couples
multipole modes. The focusing system retains $C_{\infty\mathrm v}$ symmetry for a uniaxial crystal with its optic axis (OA) along the focusing axis ($z$-axis), whereas the symmetry is reduced to $C_{2\mathrm v}$ for a biaxial crystal with its principal dielectric axes aligned with $x$, $y$ and $z$ (Fig.~\ref{fig:1}\textbf{b}). As the symmetry is lowered, the $(2n+1)$-fold degeneracy—originally protected by $\mathrm{O}(3)$ symmetry—can be partially or completely lifted, with the corresponding multipole representations reducing into a series of irreducible representations of the point group $G$ (\SIsec{3.1}). For $C_{\infty\mathrm v}$, continuous rotational symmetry ensures conservation of $m$, while mirror reflections relate the modes with $m$ and $-m$. Furthermore, $\mathbf{N}_{n0}$ and $\mathbf{M}_{n0}$ exhibit even and odd parity, respectively, with respect to a mirror plane containing the $z$-axis. We thus obtain
\begin{equation}
\begin{aligned}
D_{\mathrm N}^{(n)}\!\downarrow_{C_{\infty\mathrm v}}\simeq\mathrm A_1\oplus\bigoplus_{k=1}^{n}\mathrm E_k,\qquad D_{\mathrm M}^{(n)}\!\downarrow_{C_{\infty\mathrm v}}\simeq\mathrm A_2\oplus\bigoplus_{k=1}^{n}\mathrm E_k,
\end{aligned}
\label{eq:reduction}
\end{equation}
where $\mathrm A_1$ and $\mathrm A_2$ are the two one-dimensional representations for $m=0$ (even and odd under mirror reflection, respectively), and $\mathrm E_k$ is the two-dimensional irreducible representation spanned by the two partner modes with $m=\pm k$. When the symmetry is further reduced to $C_{2\mathrm v}$, the two partner modes can be combined to form a real multipole basis of definite mirror parity (Fig.~\ref{fig:1}\textbf{a}). Each two-dimensional representation further reduces to two one-dimensional representations, namely $\mathrm E_{2k-1}\to\mathrm B_1\oplus\mathrm B_2$ and $\mathrm E_{2k}\to\mathrm A_1\oplus\mathrm A_2$ ($k\geq1$, \SIsec{3.1}).

Equation~\eqref{eq:reduction} shows that the same irreducible representation can occur repeatedly in the multipole mode space. For example, $\mathbf N_{1,\pm1}$ and $\mathbf M_{1,\pm1}$ span two distinct subspaces transforming according to $\mathrm E_1$, thus constituting two equivalent copies of this representation. Increasing the multipole order $n$ generates infinitely many copies of each $\mathrm E_k$. The effect of dielectric anisotropy on the propagation of multipole modes can be described by the optical crystal-field coupling matrix $\mathbb G$ (\SIsec{2.3}). As $\mathbb G$ is invariant under all symmetry operations of the point group $G$, Schur's lemma implies that coupling matrix elements between inequivalent irreducible representations vanish identically, whereas coupling between distinct copies of the same irreducible representation is allowed (\SIsec{3.2}). This behaviour coincides with that governing orbital mixing in crystal field theory (Fig.~\ref{fig:1}\textbf{d}, \SIsec{1.1}).

The above reduction of the representations provides a physical picture for focal splitting in crystals. When the focal field contains modes belonging to inequivalent irreducible representations, lifting their degeneracy can cause different modes to accumulate propagation phases that vary differently across the angular spectrum, leading to spatial splitting of the focus. For example, in a biaxial crystal, linear combinations of the two $\mathrm E_1$ partner modes transform according to $\mathrm B_1$ and $\mathrm B_2$, respectively. Their degeneracy is no longer protected by symmetry, allowing the formation of spatially separated subfoci (Fig.~\ref{fig:1}\textbf{b}). In a uniaxial crystal retaining $C_{\infty\mathrm v}$ symmetry, however, the degeneracy of the two $\mathrm E_1$ partners remains protected by symmetry, yet the focus can still split axially (Fig.~\ref{fig:1}\textbf{b}).
This observation suggests that coupling between equivalent copies of the same irreducible representation may also play an important role in focal splitting. The underlying physical mechanism will be further elucidated in Fig.~\ref{fig:3}.

\subsection{Selection rules for exciting focal modes}
\begin{figure}[H]
\centering
\includegraphics[width=0.69\textwidth]{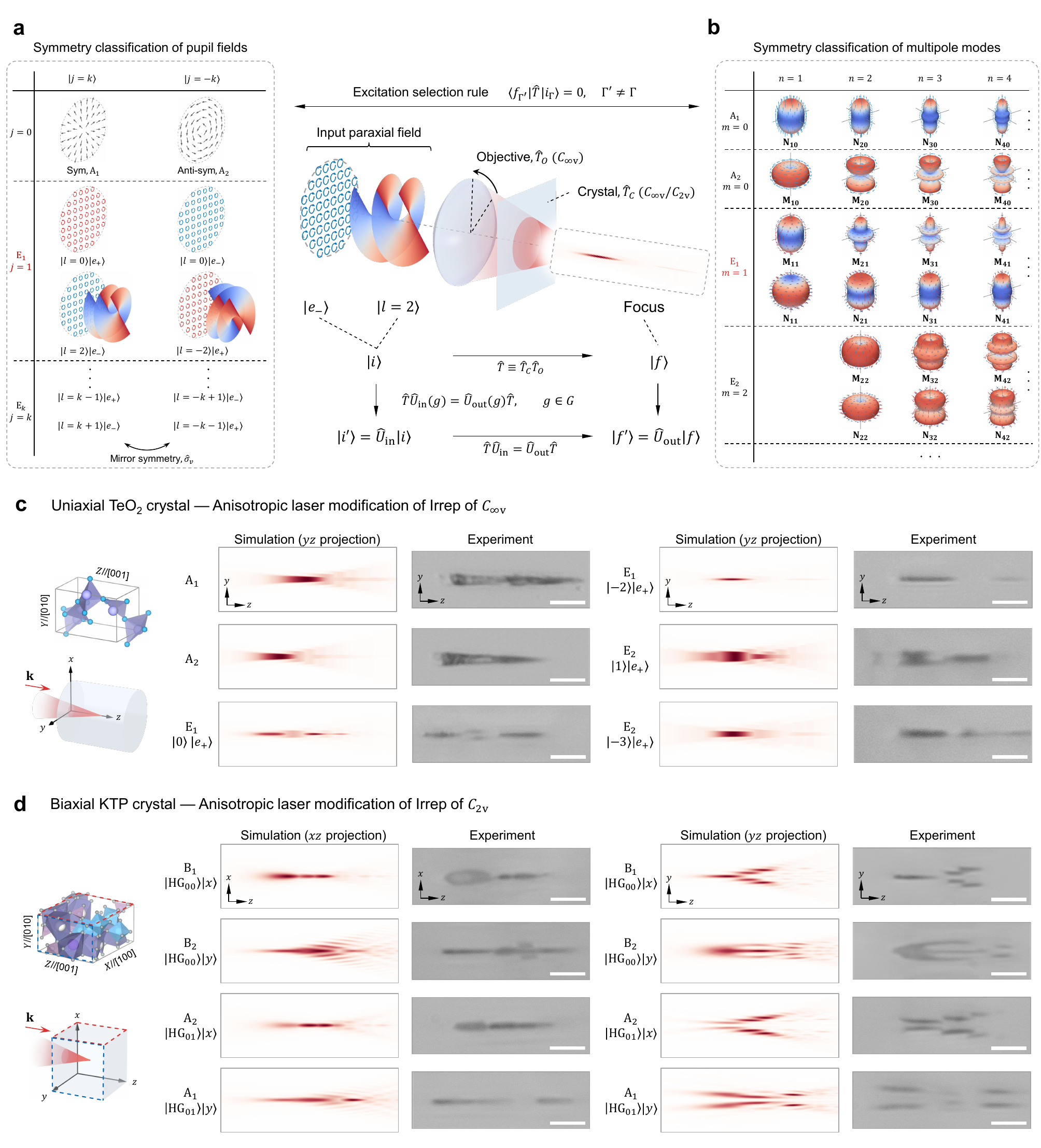}
\caption{
\textbf{Excitation selection rules for focal-field modes in crystals.}
\textbf{a} Group equivariance of the focusing operator $\hat T=\hat T_{\mathrm C}\hat T_{\mathrm O}$ and the resulting excitation selection rules for focal-field modes. $\hat T_{\mathrm O}$ describes focusing by the objective, and $\hat T_{\mathrm C}$ describes refraction and propagation through the crystal. The left panel shows the classification of paraxial input states under $C_{\infty\mathrm v}$, where $j=l+\sigma$ is the axial angular momentum quantum number. Symmetric and antisymmetric combinations of the two $j=0$ states yield radial ($\mathrm A_1$) and azimuthal ($\mathrm A_2$) polarizations, respectively. For $j=k\geq1$ and a fixed radial profile, the two independent input states are $\ket{l=k-1}\ket{e_+}$ and $\ket{l=k+1}\ket{e_-}$. Pairing each with its $j=-k$ mirror partner gives two equivalent copies of $\mathrm E_k$. For any given $j$, an input state and its $-j$ mirror partner produce focal intensity distributions that are mirror images of each other.
\textbf{b} Symmetry classification of the magnetic and electric multipole modes $\mathbf M_{nm}$ and $\mathbf N_{nm}$ under $C_{\infty\mathrm v}$. Representative modes of orders $n=1$ to $4$ are shown, with only the positive-$m$ partner for each $m=\pm k$ pair. Only the electric dipole modes $\mathbf N_{10}$ ($\mathrm A_1$) and $\mathbf N_{1,\pm1}$ ($\mathrm E_1$) have non-zero electric fields at the origin, corresponding to the axial and transverse field components, respectively.
\textbf{c} Maximum-intensity projections (MIPs) of the simulated focal intensity distributions onto the $yz$ plane and corresponding morphologies of regions modified by femtosecond laser direct writing for six input states in z-cut $\mathrm{TeO}_2$. Radial ($\mathrm A_1$) and azimuthal ($\mathrm A_2$) polarizations selectively excite the extraordinary and ordinary waves, respectively. The two $\mathrm E_1$ inputs shown belong to two equivalent copies of the representation, with $\ket{l=-2}\ket{e_+}$ being the mirror partner of $\ket{l=2}\ket{e_-}$. Although the electric field vanishes along the focusing axis for both $\mathrm A_2$ and $\mathrm E_2$, off-axis intensity can obscure their dark cores in the MIPs.
\textbf{d} MIPs of the simulated focal intensity distributions onto the $xz$ and $yz$ planes and corresponding morphologies of regions modified by femtosecond laser direct writing for four linearly polarized Hermite--Gaussian (HG) inputs in z-cut KTP. The input states $\ket{\mathrm{HG}_{00}}\ket x$, $\ket{\mathrm{HG}_{00}}\ket y$, $\ket{\mathrm{HG}_{01}}\ket x$ and $\ket{\mathrm{HG}_{01}}\ket y$ belong to $\mathrm B_1$, $\mathrm B_2$, $\mathrm A_2$ and $\mathrm A_1$, respectively. The distinct focal-field distributions for the $\mathrm B_1$ and $\mathrm B_2$ inputs reflect the inequivalence of the two orthogonal polarization directions. Scale bars, $10\,\mu\mathrm{m}$.
}
\label{fig:2}
\end{figure}

In near-threshold femtosecond laser direct writing, forming a solid focal spot requires the excitation of modes that contribute to the electric field at the focal centre. In the multipole expansion of the reference focal field, only the three electric dipole modes $\mathbf N_{10}$ and $\mathbf N_{1,\pm1}$ have a non-zero electric field at the origin, corresponding to the axial field component $E_z$ ($\mathrm A_1$) and the transverse field components $E_x$ and $E_y$ ($\mathrm E_1$ or $\mathrm B_1\oplus\mathrm B_2$), respectively (\SIsec{4.1}). How, then, does the symmetry of the pupil field determine the excitation of these modes?
We use a linear focusing operator $\hat T$ to describe the mapping from the paraxial pupil field $\ket i$ to the 3D focal field $\ket f$, such that $\ket f=\hat T\ket i$. As the focusing system preserves the symmetry of the point group $G$, applying a symmetry operation to the pupil field before focusing is equivalent to applying the same symmetry operation to the focal field after focusing (Fig.~\ref{fig:2}\textbf{a}). Therefore, the focusing operator satisfies a group-equivariance relation
\begin{equation}
\hat T\,\hat U_{\mathrm{in}}(g)
=
\hat U_{\mathrm{out}}(g)\,\hat T,
\qquad g\in G,
\label{eq:equivariance}
\end{equation}
where $\hat U_{\mathrm{in}}(g)$ and $\hat U_{\mathrm{out}}(g)$ denote the actions of the symmetry operation $g$ on the pupil field and the focal field, respectively. Equation~\eqref{eq:equivariance} directly yields the \textbf{excitation selection rule} for focal modes: A pupil field belonging to an irreducible representation $\Gamma$ can excite only focal modes of the same symmetry type, that is, $\langle f_{\Gamma'}|\hat T|i_\Gamma\rangle=0$ for $\Gamma'\neq\Gamma$ (Fig.~\ref{fig:2}\textbf{a}, \textbf{b}). Thus, to produce a non-zero electric field at the focal centre, the pupil field must contain a component of the same symmetry type as the desired electric field. Furthermore, if a set of linearly independent pupil basis vectors transforms according to an irreducible representation $\Gamma$, the corresponding focal fields form a basis for a subspace that transforms according to the same irreducible representation (\SIsec{4.2}).

We can therefore classify the focal-field components directly using the symmetry labels of the pupil states, without explicitly calculating their multipole expansion coefficients. In uniaxial crystals ($C_{\infty\mathrm v}$), we take the paraxial circularly polarized vortex states $\ket l\ket{e_\sigma}$ as a basis, where $l$ is the vortex order and $\sigma=\pm1$ denotes the two circular polarizations. The quantum number $j=l+\sigma$ associated with the projection of the total angular momentum onto the focusing axis is conserved\cite{Bliokh2011}. Accordingly, the multipole modes of the focal field that these states can excite satisfy $m=j$. Under the $C_{2\mathrm v}$ symmetry of biaxial crystals, the paraxial linearly polarized Hermite--Gaussian (HG) modes at the pupil are classified into four one-dimensional representations 
{\parfillskip=0pt\par}
\clearpage
\noindent $\mathrm A_1$, $\mathrm A_2$, $\mathrm B_1$ and $\mathrm B_2$ according to their parities under reflection in the $xz$ and $yz$ planes. As shown in Fig.~\ref{fig:2}\textbf{c}, \textbf{d}, the morphologies of the laser-modified regions produced by femtosecond laser direct writing support the simulations. In z-cut $\mathrm{TeO}_2$, all six input states with well-defined $j$ produce axisymmetric intensity distributions (neglecting optical activity), whereas in z-cut KTP, all four HG inputs produce intensity distributions symmetric about both the $xz$ and $yz$ planes.

\subsection{Controlling focal splitting through spin--orbit coupling in uniaxial crystals}

\begin{figure}[!t]
\centering
\includegraphics[width=0.69\textwidth]{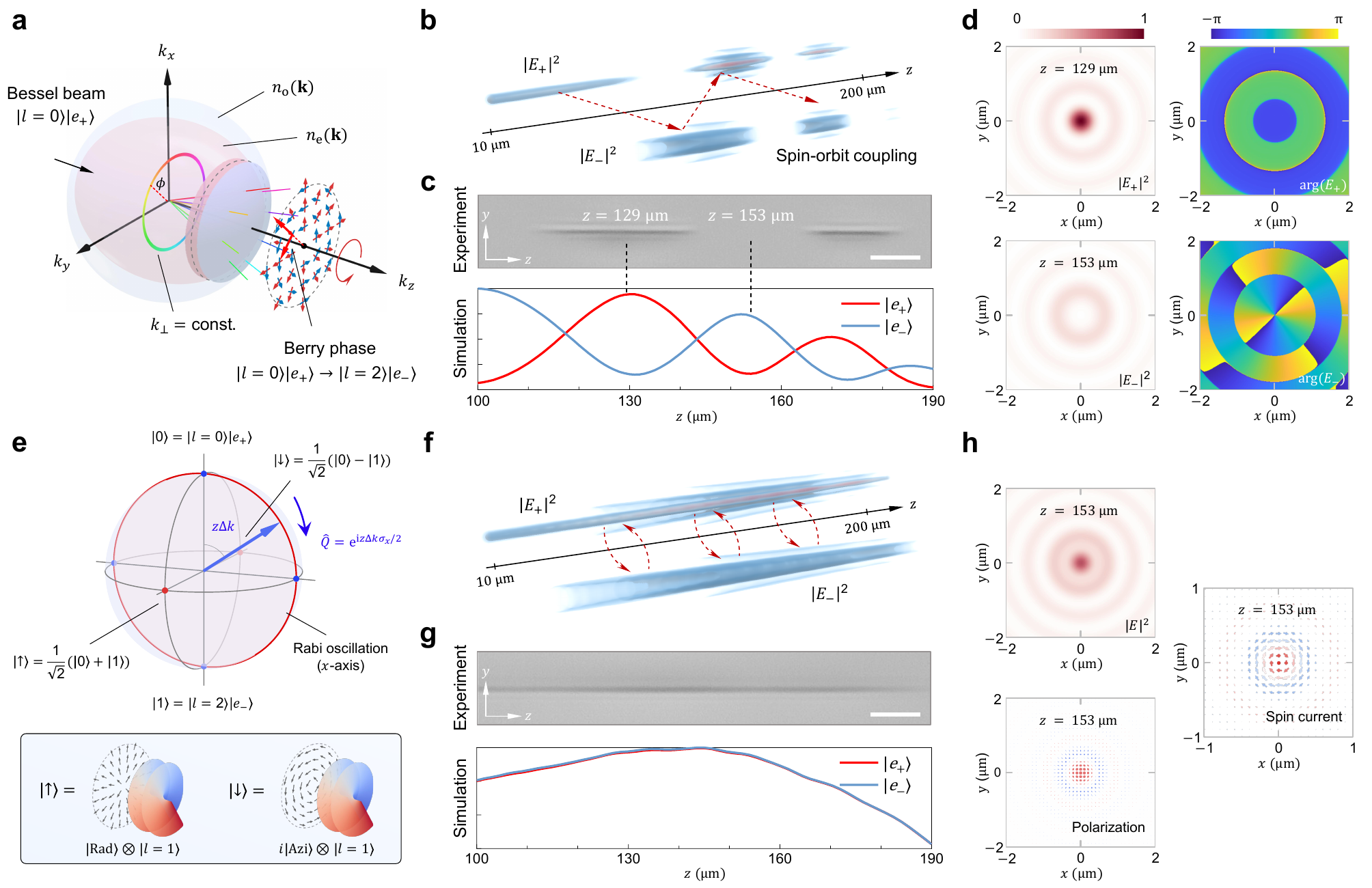}
\vspace{-0cm}
\caption{
\textbf{Focal splitting induced by spin--orbit coupling in uniaxial crystals and its suppression by selective excitation of hybrid eigenstates.}
\textbf{a} Schematic of spin--orbit coupling in z-cut $\mathrm{LiNbO}_3$ with a single-ring Bessel beam. $n_{\mathrm o}(\mathbf k)$ and $n_{\mathrm e}(\mathbf k)$ denote the refractive-index surfaces of the ordinary and extraordinary eigenmodes, respectively. The projections of the extraordinary and ordinary eigenpolarization vectors onto the $k_x$--$k_y$ plane are radial (red arrows) and azimuthal (blue arrows), respectively. At the objective pupil, $\ket0$ and $\ket1$ are expressed in the radial and azimuthal polarization basis as $\mathbf e_+=\mathrm e^{\mathrm i\phi}(\mathbf e_\rho+\mathrm i\mathbf e_\phi)/\sqrt2$ and $\mathrm e^{2\mathrm i\phi}\mathbf e_-=\mathrm e^{\mathrm i\phi}(\mathbf e_\rho-\mathrm i\mathbf e_\phi)/\sqrt2$, respectively. Radial and azimuthal polarizations exclusively excite the extraordinary and ordinary waves. The rotation of the eigenpolarization vectors with the azimuthal angle $\phi$ gives rise to the geometric phase factor $\mathrm e^{2\mathrm i\phi}$ in the spin-flip term describing the conversion from $\ket0$ to $\ket1$.
\textbf{b}--\textbf{d} Evolution of a quasi-Bessel beam with $\ket0$ as the input state. The same radial elongation phase was used in the simulations and experiments (\SIsec{7.2}). The simulated transverse focal electric field was decomposed as $\mathbf E_\perp=E_+\mathbf e_++E_-\mathbf e_-$. The intensities $|E_+|^2$ and $|E_-|^2$ of the two circularly polarized components oscillate out of phase along the propagation direction (\textbf{b}). Side-view optical image of the discontinuous laser-modified structure (top) and simulated intensities of the two components integrated over the transverse cross-section (bottom) (\textbf{c}). Intensity and phase distributions of $E_+$ at $z=129\um$ and $E_-$ at $z=153\um$ (\textbf{d}).
\textbf{e} Hybrid-order Poincaré sphere representation of the two-state system spanned by $\ket0$ and $\ket1$, which belong to two equivalent copies of the irreducible representation $\mathrm E_1$. The propagation operator $\hat Q(z)$ corresponds to a rotation about the $x$-axis, with the two hybrid eigenstates $\ket{\uparrow}$ and $\ket{\downarrow}$ located at opposite ends of the rotation axis. \textbf{f}--\textbf{g} With $\ket{\uparrow}$ as the input state, the intensities of the two circularly polarized components no longer oscillate out of phase (\textbf{f}). The laser-modified structure becomes continuous (top), and the simulated transversely integrated intensities of the two components vary in unison with propagation depth (bottom) (\textbf{g}). \textbf{h} Simulated distributions of the total intensity $|\mathbf E|^2$, local polarization state and spin current in the transverse plane at $z=153\um$. Scale bars, $10\,\mu\mathrm m$.
}
\label{fig:3}
\end{figure}

According to the excitation selection rule, $\mathrm E_1$ is the only symmetry channel that supports a transverse electric field at the focal centre in a $C_{\infty\mathrm v}$ focusing system. Yet both $\mathrm E_1$ inputs in Fig.~\ref{fig:2}\textbf{c} exhibit axial focal splitting. Can a coherent superposition of two pupil states with the same $j$, one from each copy, restore
a single solid focus? To address this question, we examine the
propagation dynamics of the two equivalent copies
of $\mathrm E_1$. For a general tightly focused beam, the difference in longitudinal wavenumber between the extraordinary and ordinary waves, $\Delta k(\theta_{\mathrm i})
=k_{z,\mathrm e}(\theta_{\mathrm i})-k_{z,\mathrm o}(\theta_{\mathrm i})$, varies with the angle of incidence. We consider an ideal Bessel beam, whose angular
spectrum is confined to a single ring
($k_\perp=\mathrm{const.}$), thereby isolating
a single beat length
(Fig.~\ref{fig:3}\textbf{a}). At fixed $k_\perp$, conservation of the axial component of total angular momentum ensures that the two $j=+1$ pupil states $\ket0=\ket{l=0}\ket{e_+}$ and
$\ket1=\ket{l=2}\ket{e_-}$, one from each copy, span a closed two-dimensional subspace (\SIsec{5.1}).

By Schur's lemma, the two partners of $\mathrm E_1$ ($j=\pm1$) share the same block of the optical crystal-field coupling matrix $\mathbb G$. In the copy basis $\{\ket0,\ket1\}$, this block takes the form (\SIsec{5.1})
\begin{equation}
\mathbf G_{\mathrm E_1}(k_\perp)
=\bar g\mathbf I_2+\Delta g\,\sigma_x,
\qquad
\bar g=\frac{g_{\mathrm e}+g_{\mathrm o}}{2},
\quad
\Delta g=\frac{g_{\mathrm e}-g_{\mathrm o}}{2},
\end{equation}
where $\sigma_x$ is the Pauli matrix that interchanges $\ket0$ and $\ket1$, and $\eta g_{\mathrm e}$ and $\eta g_{\mathrm o}$ are the first-order corrections to the longitudinal wavenumbers of the extraordinary and ordinary waves. The off-diagonal coupling $\Delta g\simeq\Delta k/(2\eta)$ drives periodic conversion between the two copies. Under the equal-transmission approximation, with the common amplitude and phase factors omitted, the copy amplitudes $\mathbf c=(c_0,c_1)^{\mathrm T}$ of the two-state superposition evolve with propagation depth $z$ according to (Fig.~\ref{fig:3}\textbf{e}, \SIsec{5.2})
\begin{equation}
\mathbf c(z)=\hat Q(z)\,\mathbf c(z=0),\qquad
\hat Q(z)=
\exp\left(
\frac{\mathrm i z\Delta k}{2}\sigma_x
\right).
\label{eq:Q_bessel}
\end{equation}
As the two states have opposite circular polarization handedness and the same $j$, the coupling between the two copies is fundamentally spin--orbit coupling constrained by conservation of the 
{\parfillskip=0pt\par}

\noindent $z$ component of total angular momentum ($\Delta l=-\Delta\sigma=\pm2$)\cite{Brasselet2009SpinOrbit}. On the hybrid-order Poincar\'e sphere, the propagation operator $\hat Q(z)$ corresponds to a rotation about the $x$-axis\cite{Yi2015HyOPS}. For input $\ket0$, the state undergoes Rabi
oscillations between the north and south poles, $\ket0$ and $\ket1$\cite{Liu2023SpinOrbitRabi} (Fig.~\ref{fig:3}\textbf{e}). In the paraxial limit, these oscillations manifest as periodic conversion between a solid zeroth-order Bessel spot and a ring carrying a second-order vortex, with the on-axis intensity $I(0,z)\propto\cos^2(z\Delta k/2)$. To probe this evolution over an extended
axial range, we used radial phase modulation
to generate an axially elongated quasi-Bessel
beam in a z-cut LN crystal
(\SIsec{7.2}). As shown in Fig.~\ref{fig:3}\textbf{b}--\textbf{d}, when the modification threshold lies between the peak intensities of the two focal profiles, laser-induced modification becomes discontinuous along the propagation direction, in agreement with the simulations.

To suppress these oscillations, we simultaneously diagonalize the evolution operators $\hat Q(z)$ at different propagation depths, obtaining two hybrid eigenstates located at opposite ends of the rotation axis on the Poincar\'e sphere (Fig.~\ref{fig:3}\textbf{e}, \SIsec{5.3})
\begin{equation}
\begin{aligned}
\ket{\uparrow}
&=\frac{\ket0+\ket1}{\sqrt2}
=\ket{\mathrm{Rad}}\otimes\ket{l=1}
\quad \longleftrightarrow\quad
\mathrm e^{\mathrm i\phi}\mathbf e_\rho,
\\[3pt]
\ket{\downarrow}
&=\frac{\ket0-\ket1}{\sqrt2}
=\mathrm i\ket{\mathrm{Azi}}\otimes\ket{l=1}
\quad\longleftrightarrow\quad
\mathrm i\mathrm e^{\mathrm i\phi}\mathbf e_\phi.
\end{aligned}
\label{eq:eigenstates_bessel}
\end{equation}
These two states correspond to radially and azimuthally polarized beams, respectively, each with an additional vortex phase of topological charge $q=+1$. During propagation, each state acquires only a global phase, with no periodic conversion between the two copies. As shown in Fig.~\ref{fig:3}\textbf{f}--\textbf{h}, with $\ket{\uparrow}$ as the input, the two circularly polarized components no longer undergo periodic conversion, the focal field retains a bright central spot along the propagation direction, and the discontinuous laser-modified structure becomes a continuous line in the experiment. Despite the recovery of a solid focal spot, the hybrid nature of $\ket{\uparrow}$ remains evident in the simulated spin current, which circulates in opposite directions in adjacent rings. In fact, imposing a vortex phase of unit topological charge on a radially or azimuthally polarized vector beam changes $j$ from $0$ to $1$, thereby satisfying the excitation selection rule for a transverse electric field at the focal centre (\SIsec{5.3}). This also provides a fundamental physical explanation for the numerical results obtained by Ye et al. and Matsumoto et al. in uniaxial crystals\cite{Ye2024TightFocusing,Matsumoto2026DoubleFocusing}.

The role of the first-order vortex can also be understood in terms of geometric phase. In both hybrid eigenstates, the additional vortex phase $\phi$ exactly cancels the phase $-\phi$ arising from the projection of the eigenpolarization onto $\mathbf e_+$, allowing the $\mathbf e_+$ components from all points on the same ring to add in phase at the focal centre. The second-order vortex phase factor $\mathrm e^{2\mathrm i\phi}$ of the $\mathbf e_-$ component is precisely the Pancharatnam--Berry (PB) geometric phase factor carried by the spin-flip term\cite{Bliokh2015} (Fig.~\ref{fig:3}\textbf{a}, \SIsec{5.1}).
In the next section, we extend this correspondence between geometric phase and angular momentum modes to biaxial crystals and construct the corresponding hybrid eigenstates.

\subsection{Aberration correction through joint control of polarization and phase} 
When the symmetry of the focusing system is reduced to $C_{2\mathrm v}$ in a biaxial crystal, the axial angular momentum quantum number $j$ is no longer conserved, but its parity remains protected by twofold rotational symmetry. Transverse dielectric anisotropy introduces first-order coupling with $\Delta j=\pm2$ in the optical crystal field (\SIsec{3.3}), successively coupling the two $j=1$ states in Fig.~\ref{fig:3} to modes with other odd values of $j$. Under $C_{2\mathrm v}$, these modes involve only the $\mathrm B_1$ and $\mathrm B_2$ irreducible representations and thus satisfy the symmetry requirements for exciting the transverse electric dipole modes $\mathbf N_{1,\pm1}$ (Fig.~\ref{fig:2}\textbf{b}, \SIsec{4.1, 4.2}).

\begin{figure}[H]
\centering
\includegraphics[width=0.69\textwidth]{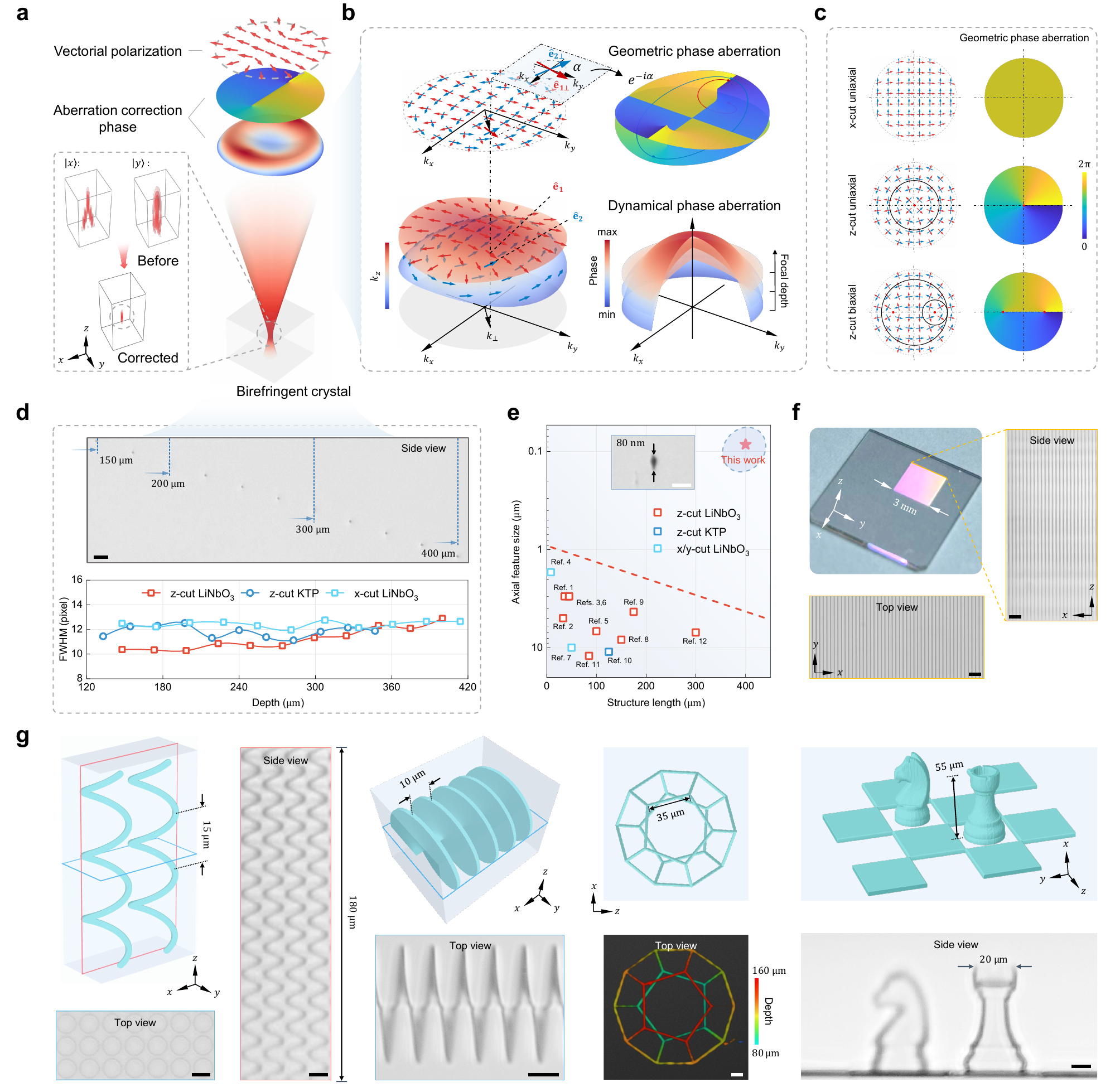}
\vspace{-0cm}
\caption{
\textbf{Aberration correction for laser writing in birefringent crystals.}
\textbf{a} Schematic of joint polarization and phase correction. Eigenpolarization matching and compensation of geometric and dynamical phase aberrations suppress birefringence-induced focal splitting and distortion. Insets, simulated focal intensity distributions in z-cut KTP before and after correction (Extended Data Fig.~\ref{fig:ED1}). 
\textbf{b} Origins of geometric and dynamical phase aberrations in a biaxial crystal. Red and blue arrows on the dispersion surfaces denote the eigenpolarization vectors $\hat{\mathbf e}_1$ and $\hat{\mathbf e}_2$, respectively, with normalized transverse projections $\hat{\mathbf e}_{1\perp}$ and $\hat{\mathbf e}_{2\perp}$. The grey disc marks the objective pupil. The azimuth $\alpha$ of $\hat{\mathbf e}_{1\perp}$ determines the geometric phase aberration, whereas longitudinal wavenumber mismatch introduces a dynamical phase aberration proportional to the focal depth (plotted with its sign reversed for clarity). On the two-sheeted Riemann surface, height and colour encode
the real part and argument of $\mathrm e^{-\mathrm i\alpha}$,
respectively. The projected optic axes are branch points. Encircling one (red curve) switches sheets and reverses the sign of the phase factor, whereas encircling both (blue curve) restores its initial value.
\textbf{c} Projected eigenpolarizations (left) and geometric phase aberrations of the selected eigenmode (right) for x-cut uniaxial (mode~2), z-cut uniaxial (mode~1) and z-cut biaxial (mode~1) crystals. Red dots mark the projected optic axes, and black loops
indicate the paths used to evaluate the polarization winding number. The charge-$1$ polarization singularity in the z-cut uniaxial crystal splits into two charge-$1/2$ singularities in the biaxial crystal. Across the branch cut connecting the two optic axes, the real eigenpolarization vector and the geometric phase compensation factor both change sign, leaving the input field continuous.
\textbf{d} Side-view optical micrograph of laser-modified regions
in z-cut LN after correction (top). Axial full width at half maximum (FWHM, in image pixels) versus writing depth in z-cut LN, z-cut KTP and x-cut LN (bottom). Scale bar, $10\um$.
\textbf{e} Axial feature size versus structure length for direct laser writing in birefringent crystals. Structure length denotes the axial span of 3D structures or the writing depth of waveguides. Labels 1--12 correspond to refs.~\citenum{Chen2021QPM},
\citenum{Wei2018NPC}, \citenum{Wei2019BeamShaping} and
\citenum{Chen2023Nanoprinting,
Yu2024Splitter,
Wang2023Sequential,
Lv2024Splitter,
Lu2023Coupler,
Zhang2022PPLN,
Butt2015KTP,
Piromjitpong2019LN,
Nguyen2017MidIR}, respectively.
Inset, a feature written near threshold in LN at a depth of $400\um$, measuring approximately $30\,\mathrm{nm}$ laterally and $80\,\mathrm{nm}$ axially. Scale bar, $100\,\mathrm{nm}$. 
\textbf{f} A $3\,\mathrm{mm}\times3\,\mathrm{mm}$ grating inscribed in z-cut LN using a corrected axially elongated beam. The grating period is $3\um$. Scale bars, $10\um$. 
\textbf{g} Laser-written structures. From left to right, an array of helices (axial length ${\sim}180\um$, pitch $15\um$) and a helical surface (pitch ${\sim}10\um$) in z-cut LN, followed by a regular dodecahedral wireframe (edge length $35\um$) and miniature chess pieces (height ${\sim}55\um$) in x-cut LN. The 3D second-harmonic generation (SHG) image of the wireframe is colour-coded by depth. Scale bars, $10\um$.
}
\label{fig:4}
\end{figure}

Following the construction of $\ket{\uparrow}$ in the previous section, we retain the zeroth-order azimuthal harmonic of the target circular polarization component $\mathbf e_+$ and expand the opposite component $\mathbf e_-$ along the odd angular momentum ladder $j=2N-1$ (\SIsec{6.1, 6.4})
\begin{equation}
\begin{aligned}
\mathbf u_1(\mathbf k_\perp)
=\frac{1}{\sqrt2}\Biggl[
&\ket{l=0}\ket{e_+} +\sum_{N\in\mathbb Z}
c_{2N}(k_\perp)
\ket{l=2N}\ket{e_-}
\Biggr].
\end{aligned}
\label{eq:u1_series}
\end{equation}
Here, $k_\perp=|\mathbf k_\perp|$ and
$\ket{l=2N}\propto\mathrm e^{2\mathrm iN\phi}$. To determine $c_{2N}$, we express the transverse field transfer matrix from the entrance pupil to the ideal focal plane in the global circular polarization basis. Accounting for objective focusing, interface
refraction and propagation through the crystal under the approximations in \SIsec{2.1, 6.1}, we obtain
\begin{equation}
\begin{aligned}
\mathbf M_\perp^{\mathrm{circ}}
(\mathbf k_\perp)
\simeq{}&
\frac{1+\cos\theta_{\mathrm t}}{2}
t\,\mathrm e^{\mathrm i\bar\Phi} \times
\begin{pmatrix}
\cos\frac{\delta}{2}
&
-\mathrm i\sin\frac{\delta}{2}
\mathrm e^{-2\mathrm i\alpha}
\\[4pt]
-\mathrm i\sin\frac{\delta}{2}
\mathrm e^{2\mathrm i\alpha}
&
\cos\frac{\delta}{2}
\end{pmatrix},
\end{aligned}
\label{eq:M_circ}
\end{equation}
where $\theta_{\mathrm t}$ is the common refraction angle of the two eigenmodes and $t$ is the common amplitude transmission coefficient. The two eigenmodes acquire additional propagation phases $\Phi_1$ and $\Phi_2$ (Extended Data Fig.~\ref{fig:ED2}), with mean $\bar\Phi=(\Phi_1+\Phi_2)/2$ and difference $\delta=\Phi_2-\Phi_1$. We define mode~1 as the eigenmode that evolves continuously into the extraordinary wave in the uniaxial limit. The azimuth of its normalized transverse eigenpolarization projection $\hat{\mathbf e}_{1\perp}$ is denoted by $\alpha(\mathbf k_\perp)$ (Fig.~\ref{fig:4}\textbf{b}). Equation~\eqref{eq:M_circ} describes an effective waveplate for each ray, with an axis orientation $\alpha$ and a phase retardance $\delta$. The spin-flip term carries the PB geometric phase factor $\mathrm e^{2\mathrm i\alpha}$ determined by the eigenpolarization orientation\cite{Bliokh2015}.

As in Fig.~\ref{fig:3}, we simultaneously diagonalize the transfer matrices $\mathbf M_\perp^{\mathrm{circ}}$ for different focusing depths at each fixed $\mathbf k_\perp$. This yields the hybrid input eigenstate $\mathbf u_1=(1,\mathrm e^{2\mathrm i\alpha})^{\mathrm T}/\sqrt2$, which excites only mode~1 (\SIsec{6.1}). The infinite angular momentum series introduced by crystal-field coupling thus sums exactly to the PB geometric phase factor $\mathrm e^{2\mathrm i\alpha(\mathbf k_\perp)}$, with $c_{2N}(k_\perp)$ as its azimuthal Fourier coefficients. In the z-cut uniaxial limit, $\alpha=\phi$ and the only non-zero coefficient is $c_2=1$, so that the input eigenstate reduces to $\ket{\uparrow}$ in Fig.~\ref{fig:3}.
The hybrid input eigenstate reveals two phase aberrations of distinct physical origins (Fig.~\ref{fig:4}\textbf{b}). The projection of the first eigenpolarization $\hat{\mathbf e}_{1\perp}$ onto $\mathbf e_+$ is $\mathbf e_+^\dagger\hat{\mathbf e}_{1\perp}=\mathrm e^{-\mathrm i\alpha}/\sqrt2$. The phase $-\alpha$ of this projection constitutes the depth-independent \textbf{geometric phase aberration}, whereas the longitudinal wavenumber mismatch introduces a \textbf{dynamical phase aberration} $\Phi_1=d_0(k_{z,1}-k_{z,\mathrm i})$ that accumulates linearly with the focusing depth $d_0$. By matching the incident polarization to the eigenpolarization and 
{\parfillskip=0pt\par}

\noindent compensating for both phase aberrations, we obtain the corrected input field
\begin{equation}
\begin{aligned}
\mathbf E_{\mathrm{in}}(\mathbf k_\perp;d_0)
&=\mathbf u_1(\mathbf k_\perp)
\mathrm e^{-\mathrm i\Phi_1(\mathbf k_\perp;d_0)}
=\hat{\mathbf e}_{1\perp}(\mathbf k_\perp)
\mathrm e^{\mathrm i[\alpha(\mathbf k_\perp)
-\Phi_1(\mathbf k_\perp;d_0)]},
\end{aligned}
\label{eq:Ein}
\end{equation}
where $k_{z,1}$ and $k_{z,\mathrm i}$ are the longitudinal wavenumbers of the first eigenwave and the incident wave, respectively.
Equation~\eqref{eq:Ein} shows that, for a given crystal configuration, both the pupil polarization and the geometric phase compensation are determined by the eigenpolarization orientation $\alpha(\mathbf k_\perp)$. Their topological properties depend on the distribution of the crystal's eigenpolarization vectors in transverse wavevector space.

As shown in Fig.~\ref{fig:4}\textbf{c} (top), in an x-cut uniaxial crystal, the eigenpolarization is nearly uniform across the entrance pupil. Approximate alignment of the incident laser polarization with the eigenpolarization of the ordinary wave therefore suffices to suppress the geometric phase aberration. In a z-cut uniaxial crystal, the extraordinary eigenpolarization is radial about the OA. Its azimuth changes by $\Delta\alpha=2\pi$ over one complete circuit along any circle centred on the OA, giving rise to a polarization singularity of topological charge $w=1$.
For a z-cut biaxial crystal, we take the plane containing the two OAs to be the $xz$ plane. A paraxial expansion of the crystal-field perturbation matrix yields (\SIsec{6.2})
\begin{equation}
\mathrm e^{2\mathrm i\alpha(\mathbf k_\perp)}
\simeq
\frac{\zeta^2-\kappa_{\mathrm b}^2}
{|\zeta^2-\kappa_{\mathrm b}^2|},
\label{eq:biaxial_topology}
\end{equation}
where $\zeta=k_x+\mathrm ik_y$ and $\pm\kappa_{\mathrm b}$ are the projected positions of the two OAs in the paraxial model. The further reduction in symmetry to $C_{2\mathrm v}$ lifts the degeneracy of the two orthogonally polarized modes at the pupil centre. The eigenpolarization lines of modes~1 and~2 form confocal hyperbolae and ellipses, respectively, with the projected OAs as their common foci (\SIfig{S3}). At the same time, the integer-charge polarization singularity of the uniaxial crystal splits into two half-integer singularities\cite{BerryJeffrey2007}. Along a closed path encircling either OA once, the eigenpolarization rotates by only $\pi$, corresponding to $w=1/2$, whereas the total topological charge remains $w=1$ for a path enclosing both OAs (Fig.~\ref{fig:4}\textbf{c}, bottom). In the outer region of the pupil ($k_\perp\gg\kappa_{\mathrm b}$), expanding equation~\eqref{eq:biaxial_topology} to first order in $\kappa_{\mathrm b}^2/k_\perp^2$ gives the azimuthal harmonic expansion of the $\mathbf e_-$ component (\SIsec{6.4})
\begin{equation}
\mathrm e^{2\mathrm i\alpha}
\simeq
\underbrace{\mathrm e^{2\mathrm i\phi}}_{j=1}
+
\frac{\kappa_{\mathrm b}^2}{2k_\perp^2}
\left(
\underbrace{\mathrm e^{4\mathrm i\phi}}_{j=3}
-
\underbrace{1}_{j=-1}
\right).
\label{eq:biaxial_harmonics}
\end{equation}
Comparison with equation~\eqref{eq:u1_series} shows that the $j=1$ hybrid eigenstate in Fig.~\ref{fig:3} acquires, to first order, two additional angular momentum components, $j=-1$ and $j=3$, corroborating the $\Delta j=\pm2$ ladder coupling predicted by optical crystal-field perturbation theory.
Near the pupil centre ($k_\perp\ll\kappa_{\mathrm b}$), the eigenpolarization approaches uniform linear polarization, whereas in the outer region it asymptotically approaches radial polarization. We can therefore approximate the required vector polarization distribution using a single $m=1$ S-waveplate (\SIfig{S13}).

Joint polarization and phase correction suppressed birefringence-induced focal splitting and distortion in uniaxial and biaxial crystals of various orientations,
as confirmed by focal-field simulations and laser-writing experiments (Fig.~\ref{fig:4}\textbf{a} and
Extended Data Figs.~\ref{fig:ED1}, \ref{fig:ED3}). In z-cut LN, the laser-modified regions remained compact and nearly circular as the writing depth increased from $150$ to $400\um$.
The axial full width at half maximum (FWHM) measured from side-view optical microscopy varied only modestly with depth in z-cut LN, z-cut KTP and x-cut LN (Fig.~\ref{fig:4}\textbf{d}). Using an oil-immersion objective at near-threshold pulse energies, we achieved an axial feature size of approximately $80\,\mathrm{nm}$ (measured by the maximum greyscale gradient method) at a depth of
$400\um$ in LN, which is one to two orders of magnitude smaller than those reported in the studies compiled in Fig.~\ref{fig:4}\textbf{e}. With a water-immersion objective offering a longer
working distance, the writing depth was further extended to $1\,\mathrm{mm}$ in z-cut KTP, as demonstrated by continuous helical arrays (Extended Data Fig.~\ref{fig:ED4}).

Because the required eigenpolarization distribution
and geometric-phase correction are independent of
depth for a given crystal orientation, only the
scalar dynamical-phase correction needs to be updated
on the spatial light modulator (SLM) as the writing
depth changes (\SIfig{S10}).
This scalar phase control also allowed us to shape
the corrected focal field (\SIsec{7.2}).
Using an axially elongated focus, we inscribed a
$3\,\mathrm{mm}\times3\,\mathrm{mm}$ grating with
a period of $3\um$ in z-cut LN
(Fig.~\ref{fig:4}\textbf{f} and \SIfig{S9}).
We also demonstrated dual-focus generation and
parallel multifocal writing in crystals (\SIfig{S8}). To further illustrate the versatility of our approach in fabricating complex 3D structures, we wrote arrays of helices and a helical surface in z-cut LN, as well as a dodecahedral wireframe and miniature chess pieces in x-cut LN (Fig.~\ref{fig:4}\textbf{g}).

\subsection{Fabrication of 3D nonlinear optical devices}

Joint polarization and phase correction enabled us to
tailor the optical responses of bulk LN in three dimensions. We used this capability to control
the generation and propagation of second-harmonic (SH)
light by laser patterning the second-order susceptibility
$\chi^{(2)}(\mathbf r)$ and the linear refractive index
$n(\mathbf r)$.

We first used local laser-induced amorphization to
modulate $\chi^{(2)}(\mathbf r)$, shaping the SH wavefront
through interference of the waves generated throughout
the crystal. In nonlinear detour-phase holography, the Fourier shift theorem
allows us to encode phase in 3D by laterally
displacing each modified unit by $\Delta x$, introducing
a phase factor $\mathrm e^{\mathrm i k_x\Delta x}$ into
the corresponding spatial-frequency
{\parfillskip=0pt\par}

\begin{figure}[H]
\centering
\includegraphics[width=0.69\textwidth]{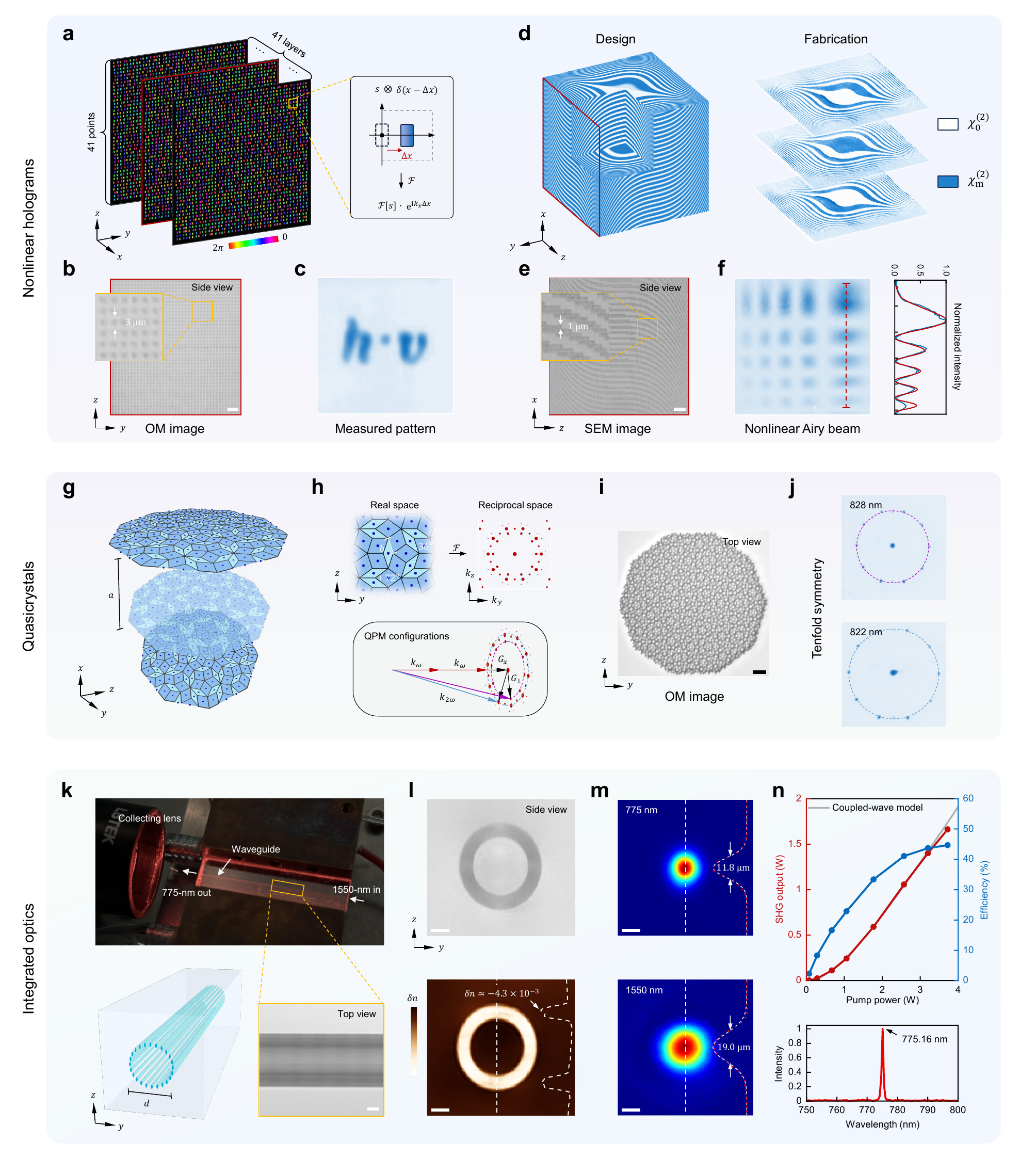}
\vspace{-0.0cm}
\caption{
\textbf{Fabrication of 3D nonlinear devices.}
\textbf{a}--\textbf{c} 3D nonlinear hologram based on the detour-phase principle, where phase is encoded by shifting the modulation unit $s$ by $\Delta x$ (\textbf{a}). Side-view optical image of the structure, with the white box marking an individual encoding pixel (\textbf{b}). Measured far-field SH pattern ``$h\cdot\nu$'' (\textbf{c}). 
\textbf{d}--\textbf{f} Nonlinear volume hologram. Designed $\chi^{(2)}$ distribution (left) and SHG images of three cross-sections of the fabricated hologram (right).
$\chi_0^{(2)}$ and $\chi_{\mathrm{m}}^{(2)}$ denote the susceptibilities of the unmodified and modified regions, respectively (\textbf{d}). SEM image of the fabricated structure (\textbf{e}). Far-field SH intensity of the 2D Airy beam. The red and blue curves show the theoretical and experimental normalized intensity profiles, extracted along the red dashed line (\textbf{f}). 
\textbf{g}--\textbf{j} Nonlinear quasicrystal. The layer spacing along $x$ is $a=3.4\,\mu\mathrm{m}$ and the edge length of each Penrose rhombus is $b=1.89\,\mu\mathrm{m}$ (\textbf{g}). Voxel positions (blue dots) and their transverse Fourier spectrum (top). Quasi-phase-matching (QPM) configurations satisfying $2\mathbf{k}_{\omega}+\mathbf{G}_x+\mathbf{G}_{\perp}=\mathbf{k}_{2\omega}$, where $\mathbf{G}_x$ and $\mathbf{G}_{\perp}$ arise from the longitudinal periodicity and transverse quasiperiodicity, respectively (bottom) (\textbf{h}). 
Image of the fabricated structure (\textbf{i}). 
Tenfold rotationally symmetric far-field SH patterns generated at pump wavelengths of $828\,\mathrm{nm}$ (top) and $822\,\mathrm{nm}$ (bottom) (\textbf{j}). 
\textbf{k}--\textbf{n} Depressed-cladding waveguide in PPLN for continuous-wave SHG.
Measurement setup (top), waveguide schematic (bottom left, core diameter $d\approx30\,\mu\mathrm{m}$) and top-view image (bottom right) (\textbf{k}). 
Cross-sectional image of the fabricated waveguide (top) and the corresponding refractive-index change (bottom) (\textbf{l}). Measured mode profiles at $775\,\mathrm{nm}$ (SH, top) and $1550\,\mathrm{nm}$ (pump, bottom). Gaussian fits (white dashed curves) to the intensity profiles (red dots) extracted along the vertical dashed lines yield full widths at half maximum of the modes (\textbf{m}). 
Absolute frequency-doubling efficiency and SH output power as functions of on-chip pump power (top); the grey curve shows the SH power predicted by the coupled-wave model. 
Spectrum of the output SH light (bottom) (\textbf{n}). 
All scale bars are $10\,\mu\mathrm{m}$.
}
\label{fig:5}
\end{figure}

\noindent component
(Fig.~\ref{fig:5}\textbf{a}).
At a fixed pixel pitch, increasing the number of encoding
layers extends the space-bandwidth product of the hologram
but requires uniform pixel morphology throughout the
writing depth.
We fabricated a $41\times41\times41$ hologram comprising
$68{,}921$ encoded pixels, with 4.1 times
as many layers and nearly 27 times as many pixels as the
$16\times16\times10$ hologram previously demonstrated
in LN\cite{Chen2021QPM}.
Side-view microscopy revealed uniform pixel morphology, and the far-field SH distribution
reproduced the designed $h\cdot\nu$ pattern
(Fig.~\ref{fig:5}\textbf{b}, \textbf{c}).

Recording the fine interference fringes of a
nonlinear volume hologram places a further demand on
axial resolution\cite{Liu2020NonlinearVolume}.
To generate a two-dimensional SH Airy beam, we modulated $\chi^{(2)}(\mathbf r)$ in LN according to the calculated interference pattern between the target field and the pump-induced nonlinear polarization (Fig.~\ref{fig:5}\textbf{d}).
Scanning electron microscopy (SEM) revealed well-defined voxels with axial dimensions below $1\,\mu\mathrm m$ (Fig.~\ref{fig:5}\textbf{e}), approximately sevenfold smaller than in previous studies\cite{Liu2020NonlinearVolume}. The reconstructed SH Airy beam exhibited a far-field intensity profile in close agreement with
theory (Fig.~\ref{fig:5}\textbf{f}). We further extended 3D nonlinear photonic structuring to aperiodic order, tuning the
SH emission angles through the pump wavelength.
We generated a Penrose tiling by recursively subdividing
Robinson triangles\cite{DAndrea2023Robinson}, inscribed
a voxel at the centre of each rhombus and stacked the
layers periodically along the propagation axis to form
a 3D nonlinear quasicrystal
(Fig.~\ref{fig:5}\textbf{g}, \textbf{i}). The resulting transverse Fourier spectrum contains
tenfold-symmetric sets of peaks at different
$|\mathbf G_\perp|$ (Fig.~\ref{fig:5}\textbf{h}).
Tuning the pump wavelength from $828$ to $822\,\mathrm{nm}$
selected a different set of reciprocal vectors through
quasi-phase matching (QPM), changing the SH diffraction angle
while preserving the tenfold rotational symmetry of the
pattern (Fig.~\ref{fig:5}\textbf{j}).
This wavelength selectivity could enable tunable information encoding
or nonlinear beam splitting\cite{Xu2024Quasicrystal}.

We next exploited 3D refractive-index patterning
for high-power continuous-wave (CW) second-harmonic
generation (SHG) in periodically poled lithium
niobate (PPLN). Although thin-film lithium niobate waveguides achieve high normalized SHG conversion efficiency through strong optical confinement, their small effective mode areas make them susceptible to photorefractive damage and thermal accumulation at high pump powers\cite{Wang2026FaradayCage}. By contrast, femtosecond-laser-written cladding waveguides can support large effective mode areas while preserving the periodically poled core\cite{Osellame2007PPLN}, making them attractive platforms for watt-level SHG. However, birefringence-induced focal distortions have compromised the uniformity of cladding modifications, limiting further reductions in propagation loss and improvements in SHG efficiency\cite{Li2022FemtosecondWaveguides,Piromjitpong2019LN}. Using joint polarization–phase correction, we fabricated a depressed-cladding waveguide in a 4-cm-long PPLN crystal (Fig.~\ref{fig:5}\textbf{k}). The modified cladding exhibited a highly uniform negative refractive-index change of $\delta n\simeq-4.3\times10^{-3}$ (Fig.~\ref{fig:5}\textbf{l}).
The waveguide supported near-Gaussian modes at both 1550 and 775 nm (Fig.~\ref{fig:5}\textbf{m}), with a measured propagation loss below $0.25~\mathrm{dB/cm}$ at 1550 nm. Under CW pumping, the SH output at $775.16~\mathrm{nm}$ increased from 1 to 1.66 W as the on-chip pump power rose from approximately 2.5 to 3.72 W, in agreement with the prediction of the coupled-wave model (Fig.~\ref{fig:5}\textbf{n}).
At 3.72 W, we achieved an absolute conversion efficiency of 44.7\%, nearly twice that previously reported for a femtosecond-laser-written PPLN waveguide (23.5\% at 8.5 W)\cite{Waidhas2026}, while using less than half the pump power.
This low-loss waveguide offers a promising platform for high-power integrated light sources and quantum control of atoms.

\subsection{Conclusion}
The optical crystal-field theory provides an analytical framework for understanding and correcting focal splitting in anisotropic crystals.
The equivariance of the focusing operator under the
system's point group imposes strict excitation selection
rules. Crystal-field perturbation theory reveals how
degeneracy lifting between inequivalent irreducible
representations and hybridization between equivalent
copies of the same representation contribute to focal
splitting.
Each symmetry channel supporting a transverse field
at the focal centre ($\mathrm E_1$ in $C_{\infty\mathrm v}$,
$\mathrm B_1$ and $\mathrm B_2$ in $C_{2\mathrm v}$)
contains equivalent copies that can couple.
In configurations with polarization singularities,
symmetry selection, local eigenpolarization matching
and scalar wavefront correction are each insufficient
to guarantee a single focus with a non-zero transverse
field at its centre. By matching the eigenpolarization and compensating the
geometric and dynamical phases, we construct hybrid input
eigenstates that suppress conversion between equivalent copies.
This approach mitigates the trade-off between writing precision
and depth across crystal symmetries and orientations, enabling
3D patterning of both the nonlinear susceptibility
and refractive index in bulk crystals.

The symmetry constraints on excitation and mode coupling extend beyond laser writing. The framework could describe focusing and propagation
in liquid crystals\cite{Slussarenko2016Guiding} and layered van der Waals crystals\cite{Hu2026Transport}, and potentially light scattering in optically active and anisotropic nanoparticles\cite{Chen2026BrownianSpinLocking}.
More broadly, optical orbitals and mode hybridization
could guide the design of 3D vector fields with tailored polarization textures\cite{Mkhumbuza2026}, spin and orbital angular momenta\cite{Shen2026Topological} and multipole distributions for super-resolution imaging\cite{Chang2026Superresolution} or optical trapping\cite{Wu2025OpticalTorque}.

\clearpage
\begin{methods}
\subsection{Calculation of focal fields in birefringent crystals}
We calculated the tightly focused vector field inside birefringent crystals by combining the Debye vector diffraction integral with an analysis of the plane-wave eigenmodes in anisotropic media (\SIsec{2.1}). 
Solving the vector wave equation over the range of transverse wavevectors admitted by the objective's numerical aperture yielded two forward-propagating plane-wave eigenmodes at each $\mathbf{k}_{\perp}=(k_x,k_y)$. Each mode is characterized by a longitudinal wavenumber $k_{z,j}$ and an eigenpolarization vector $\hat{\mathbf e}_j$ ($j=1,2$).
The complex amplitudes of the two transmitted eigenmodes were determined by enforcing the continuity of the tangential components of the electric and magnetic fields at the interface between the incident medium and the crystal. The additional phase accumulated by each eigenmode during propagation from the interface to the focal plane was also taken into account. 
Finally, the contributions of the two eigenmodes were coherently summed and integrated over the full angular spectrum, yielding the 3D vectorial electric field distribution in the focal region.

We computed maximum-intensity projections of the
simulated focal intensity $I(\mathbf r)=|\mathbf E(\mathbf r)|^2$
for comparison with the laser-modified structures in the
main text and Supplementary Information.
For example, in Fig.~\ref{fig:2}\textbf{c}, \textbf{d}, the projections
onto the $yz$ and $xz$ planes are given by
$I_{yz}(y,z)=\max_x I(x,y,z)$ and
$I_{xz}(x,z)=\max_y I(x,y,z)$, respectively.

For Fig.~\ref{fig:3}\textbf{c}, \textbf{g}, we integrated the intensity of each transverse circular polarization component over a $10\um\times10\um$ window $\mathcal D$ at each depth $z$. In each panel, we divided both curves by the same normalization factor. The resulting integrated intensities were

\begin{equation}
\mathcal I_\pm(z)=
\iint_{\mathcal D}|E_\pm(x,y,z)|^2\,\mathrm dx\,\mathrm dy.
\label{eq:circular_polarization}
\end{equation}

The spin-current distribution shown in Fig.~\ref{fig:3}\textbf{h} was calculated from the numerically obtained 3D complex electric field in the focal region. To characterize the circulation associated with the local polarization structure, the electric spin term from the classical Poynting energy flow decomposition in isotropic media was adopted as an approximation\cite{AielloBerry2015, Mkhumbuza2026}:
\begin{equation}
\mathbf J_{\mathrm{s}}^{(E)}(\mathbf r)
\propto
\nabla\times
\operatorname{Im}
\left[
\mathbf E^*(\mathbf r)\times\mathbf E(\mathbf r)
\right].
\label{eq:electric_spin_current}
\end{equation}

\subsection{Preparation of the input field through polarization and phase control}
We used a phase-only spatial light modulator (SLM)
and an $m=1$ S-waveplate to prepare the input modes
in Fig.~\ref{fig:2}\textbf{c}, \textbf{d}.
For z-cut $\mathrm{TeO}_2$ (Fig.~\ref{fig:2}\textbf{c}),
we used radially and azimuthally polarized beams and
four circularly polarized beams with angular dependence
$\mathrm e^{\mathrm i l\phi}\mathbf e_+$ ($l=0,-2,+1,-3$).
For z-cut KTP (Fig.~\ref{fig:2}\textbf{d}), we used
the $\mathrm{HG}_{00}$ and $\mathrm{HG}_{01}$ modes,
each linearly polarized along $x$ or $y$.
The writing depths were $20\um$ in $\mathrm{TeO}_2$
and $60\um$ in KTP. The pulse energy was adjusted
individually for each input mode.

For single-focus aberration correction, we prepared
the incident polarization and phase profiles according to equation~\eqref{eq:Ein} for mode~1 and analogously for the ordinary wave (mode~2) in
x-cut uniaxial crystals. For z-cut uniaxial crystals, the incident linear polarization was aligned with the $0^\circ$ fast axis of an $m=1$ S-waveplate (VR1-1030, LUBON) to generate the desired radial polarization distribution. For x-cut uniaxial crystals, a uniform linearly polarized incident beam was used. For z-cut biaxial crystals, the radial polarization generated by the same S-waveplate was used to approximate the required eigenpolarization distribution (\SIsec{6.4}). For crystals with a tilted optic axis, the S-waveplate was laterally translated to align its centre with the projected optic axis in the pupil (Extended Data Fig.~\ref{fig:ED5}).

For scalar phase modulation, we first specified the nominal focusing depth $d_0$ and calculated the dynamical-phase aberration $\Phi_1(\mathbf{k}_{\perp};d_0)$ of the first eigenmode. The scalar phase prescribed by Eq.~\eqref{eq:Ein} is $\alpha(\mathbf{k}_{\perp})-\Phi_1(\mathbf{k}_{\perp};d_0)$. Before displaying the phase pattern on the SLM, we removed the piston and defocus components from $\Phi_1$ to reduce the required phase modulation amplitude and the density of phase wraps (\SIsec{7.3}). The scanning trajectory of the three-axis translation stage was adjusted to compensate for the resulting axial shift of the focus.
For dual-focus fabrication, a binary phase grating was superimposed on the aberration-correction phase. For multifocal parallel writing, the phase pattern for each layer was generated using the optimal rotation angle algorithm and combined with the corresponding aberration-correction phase (\SIsec{7.2}). 

For the corrected elongated beams in \SIfig{S9},
we replaced $-\Phi_1$ in equation~\eqref{eq:Ein} with
the elongation phase in Supplementary Eq.~(7.2), while retaining the polarization and geometric-phase correction. In Fig.~\ref{fig:3}, both input states shared the same
radial elongation phase in the simulations and experiments.
For this phase design, we replaced $k_{z,1}$ in
Supplementary Eq.~(7.2) with
$k_{z,\mathrm{ref}}=\sqrt{(n_{\mathrm{ref}}k_0)^2-
|\mathbf k_\perp|^2}$, using
$n_{\mathrm{ref}}=2.15$, $d_0=80\um$ and an air objective
with $\mathrm{NA}=0.9$.
The reference input was circularly polarized ($\ket0$).
For $\ket{\uparrow}$, we used radial polarization with an
additional vortex phase factor $\mathrm e^{\mathrm i\phi}$.

\subsection{Crystal samples and laser fabrication setup}
The z-cut $\mathrm{LiNbO}_3$ and z-cut $\mathrm{TeO}_2$ crystals (Hefei Kejing Materials Technology) each measured $10\times10\times0.5\,\mathrm{mm}^3$, whereas the x-cut $\mathrm{LiNbO}_3$ crystals measured $10\times10\times1\,\mathrm{mm}^3$. The KTP crystal (Shanghai Crylink Technology) had dimensions of $2\,\mathrm{mm}$, $8\,\mathrm{mm}$ and $10\,\mathrm{mm}$ along the $[100]$, $[010]$ and $[001]$ crystallographic directions, respectively. The z-cut PPLN waveguide sample was $4\,\mathrm{cm}$ long.

Laser direct writing was performed using a femtosecond laser (CARBIDE, Light Conversion) operating at a central wavelength of $1030\,\mathrm{nm}$, a pulse duration of $178\,\mathrm{fs}$ and a maximum repetition rate of $1\,\mathrm{MHz}$. The expanded laser beam was directed onto a phase-only liquid-crystal spatial light modulator (X15213-03L, Hamamatsu Photonics). A blazed grating was superimposed on the phase pattern, and the $+1$ diffraction order was selected by spatial filtering. The modulated beam was then relayed onto the objective pupil through a $4f$ beam-reduction system comprising lenses with focal lengths of $750\,\mathrm{mm}$ and $300\,\mathrm{mm}$, corresponding to a reduction ratio of $0.4$.

The pulse energy was adjusted using a half-wave plate and a polarizing beam splitter. A second half-wave plate, mounted on a motorized rotation stage (MRS312, Beijing Optical Century Instrument), was used to align the incident laser polarization with the $0^\circ$ fast axis of the S-waveplate. The S-waveplate was mounted on an $x$--$y$ translation stage to adjust its position relative to the incident beam. The samples were mounted on a three-axis precision translation stage (QFL-100-100-60CG, Beijing Auspicious-Precision) for 3D scanning. We used a $100\times$ air objective ($\mathrm{NA}=0.9$, MPLFLN100X, Evident) for the experiments in Figs.~\ref{fig:2} and~\ref{fig:3} and for grating inscription in Fig.~\ref{fig:4}\textbf{f}.
A $60\times$ water-immersion objective ($\mathrm{NA}=1.0$, CFI Apochromat NIR60X W, Nikon) was used for the fabrication of the PPLN depressed-cladding waveguide (Fig.~\ref{fig:5}\textbf{k}--\textbf{n}).
All other structures shown in Figs.~\ref{fig:4} and~\ref{fig:5} were fabricated using a $100\times$ oil-immersion objective ($\mathrm{NA}=1.25$). All laser energies were measured before the objective.

\subsection{Fabrication of 3D nonlinear devices}
The 3D nonlinear holographic structures based on the detour-phase were fabricated using a point-by-point exposure scheme, with $25$ pulses delivered at each point. The pulse energy was adjusted between $50$ and $65\,\mathrm{nJ}$ depending on the writing depth to further improve the uniformity of the written voxels. 
The 3D nonlinear volume holographic structure was inscribed layer by layer using a raster-scanning approach. The pulse energy was adjusted between $25$ and $30\,\mathrm{nJ}$ depending on the writing depth, with a spacing between adjacent scan lines of $400\,\mathrm{nm}$ and a pulse density of $100\,\mathrm{pulses}/\mu\mathrm{m}$ along the scanning direction. 
The quasicrystal structure was fabricated using a point-by-point exposure scheme, with five laser pulses delivered at each point. The pulse energy was adjusted between $30$ and $35\,\mathrm{nJ}$ depending on the writing depth.
The PPLN depressed-cladding waveguide was fabricated using the multiscan method. The cladding tracks were written with a pulse energy of $45\,\mathrm{nJ}$ at a scanning speed of $10\,\mathrm{mm}\,\mathrm{s}^{-1}$. Adjacent tracks were separated by $1.1\,\mu\mathrm{m}$, and the pulse density along each track was $50\,\mathrm{pulses}/\mu\mathrm{m}$.

\subsection{Post-processing and structural characterization}
To obtain side-view images of the laser-modified regions, the sample facets were mechanically polished using an automatic precision polishing machine (UNIPOL-802, Shenyang Kejing Auto-instrument). The polished side facets of the $\mathrm{LiNbO}_3$ samples were etched in a $40\,\mathrm{wt}\%$ aqueous HF solution for $10\,\mathrm{min}$ before SEM imaging (JSM-6700F, JEOL).

To obtain the refractive-index change profile of the PPLN depressed-cladding waveguide, the optical path difference (OPD) distribution was measured using a wavefront sensor (SID4, Phasics) mounted on an optical microscope. Taking the unmodified region as the reference, the refractive-index change was calculated from the OPD variation $\delta\mathrm{OPD}$ and the structure thickness $\delta L$ according to:
\begin{equation}
\delta n=\frac{\delta\mathrm{OPD}}{\delta L}.
\label{eq:methods_index_change}
\end{equation}

3D nonlinear structures were characterized by SHG imaging using a multiphoton confocal microscope (A1R MP+, Nikon). A fundamental beam at $900~\mathrm{nm}$ was used to excite the structures, generating SH signal at $450~\mathrm{nm}$ for imaging.

\subsection{Device characterization}
To characterize the far-field SH diffraction patterns, we illuminated the nonlinear holographic and quasicrystalline structures with femtosecond pulses from a tunable mode-locked Ti:sapphire oscillator (Tsunami, Spectra-Physics). The central wavelength was continuously tunable from $780$ to $830\,\mathrm{nm}$, with a repetition rate of $80\,\mathrm{MHz}$ and a pulse duration of $100\,\mathrm{fs}$. A half-wave plate was used to align the linear polarization of the fundamental beam with the $z$-axis of the $\mathrm{LiNbO}_3$ crystal, thereby exploiting the $d_{33}$ nonlinear coefficient for SHG. The fundamental beam was focused onto the fabricated structures inside the crystal using a lens with a focal length of $200\,\mathrm{mm}$, yielding a focal spot diameter of approximately $100\,\mu\mathrm{m}$. After filtering out the residual fundamental light with a short-pass filter, the SH far-field diffraction pattern was recorded using a beam profiler (LBP2 series, Newport).

The PPLN waveguide was pumped using a CW laser (FL-SLM Series, Changchun New Industries Optoelectronics Technology) with a central wavelength of $1550\,\mathrm{nm}$ and a linewidth less than $10\,\mathrm{kHz}$. A half-wave plate was used to adjust the incident linear polarization so that its electric-field direction was parallel to the crystal $z$-axis, thereby maximizing the SHG efficiency. The fundamental beam was coupled into the waveguide input facet using an aspheric lens  with a focal length of $50\,\mathrm{mm}$. The waveguide sample was mounted on a custom temperature-controlled stage attached to a five-axis precision positioning stage (ULTRAlign, Newport) to enable precise control of the operating temperature and adjustment of the coupling position. The temperature was set to $38.2\,^\circ\mathrm{C}$ during the measurements. The output light was collected using an aspheric lens with $\mathrm{NA}=0.5$. A short-pass filter (MEFH10-900SP, LUBON) with a cutoff wavelength of $900\,\mathrm{nm}$ was used to remove the residual fundamental light and isolate the $775\,\mathrm{nm}$ SH signal. The SH output power and spectrum were then measured.

To determine the absolute SHG conversion efficiency of the waveguide, the incident beam diameter was adjusted to minimize coupling losses. The absolute conversion efficiency was defined as the ratio of the on-chip SH power to the on-chip fundamental pump power. 

The model presented in Fig.~\ref{fig:5}\textbf{n} of the main text is based on coupled-wave equations that account for pump depletion and propagation losses\cite{Franken2026UV}:
\begin{equation}
\begin{aligned}
\frac{\mathrm{d}a_1}{\mathrm{d}L}
=-\mathrm{i}w_{\mathrm{SHG}} a_2a_1^*\mathrm{e}^{\mathrm{i}\Delta kL}
-\frac{\alpha_1}{2}a_1, \qquad
\frac{\mathrm{d}a_2}{\mathrm{d}L}
=-\mathrm{i}w_{\mathrm{SHG}} a_1^2\mathrm{e}^{-\mathrm{i}\Delta kL}
-\frac{\alpha_2}{2}a_2,
\end{aligned}
\end{equation}
where $a_1$ and $a_2$ are the normalized complex amplitudes of the fundamental and SH waves, respectively, $\Delta k$ is the phase mismatch, and $\alpha_j$ denotes the power attenuation coefficient.
The waveguide length was $L_{\mathrm{total}}=4\,\mathrm{cm}$. The propagation losses at $1550\,\mathrm{nm}$ and $775\,\mathrm{nm}$ were set to $\xi_1=0.25\,\mathrm{dB/cm}$ and $\xi_2=0.85\,\mathrm{dB/cm}$, respectively, and converted according to $\alpha_j=(\ln 10/10)\xi_j$. The nonlinear coupling coefficient was calculated from the transverse mode overlap under the Gaussian-mode approximation:
\begin{equation}
w_{\mathrm{SHG}}=\sqrt{\frac{2\omega_1^2}{\varepsilon_0c^3n_1^2n_2}}\,d_{\mathrm{QPM}}\left|\iint u_2^*u_1^2\,\mathrm{d}A\right|,
\qquad d_{\mathrm{QPM}}=\frac{2}{\pi}d_{33},
\end{equation}
where $u_1$ and $u_2$ denote the normalized transverse mode profiles of the fundamental and second-harmonic waves, respectively, satisfying $\iint |u_j|^2\,\mathrm{d}A=1$ ($j=1,2$). The fitted FWHMs of their intensity distributions $|u_j|^2$ were $19.0\,\mu\mathrm{m}$ and $11.8\,\mu\mathrm{m}$, respectively. The refractive indices of the material at the fundamental and SH wavelengths were $n_1$ and $n_2$, respectively. Here, $\omega_1$ is the angular frequency of the fundamental wave, and the second-order nonlinear coefficient was set to $d_{33}=25\,\mathrm{pm/V}$. The factor $2/\pi$ accounts for first-order QPM with a $50\%$ poling duty cycle. The calculation assumed perfect phase matching ($\Delta k=0$) and neglected two-photon absorption. The input boundary conditions were $a_1(0)=\sqrt{P_{\mathrm{in}}}$ and $a_2(0)=0$. The SH output power was calculated as $P_{\mathrm{out}}=|a_2(L_{\mathrm{total}})|^2$.
\end{methods}

\begin{addendum}
\item 
\setlength{\emergencystretch}{5em}
The work was funded by the National Key R\&D Program of China (No.2024YFB4505100); National Natural Science Foundation of China (U2541221; 62505159; 62605239; 62175086); Original Exploratory Program of the National Natural Science
Foundation of China (62650067); Scientific and Technological Innovation Project of Changbaishan Laboratory, Jilin Province (CBS2026007). Zhen-Ze Li is grateful for the support from the Youth Talent Promotion Project of the China Association for Science and Technology, Shuimu Tsinghua Scholar Program, and China Postdoctoral Science Foundation (2025T180228, 2024M761640). Ze-Zheng Li is grateful for the support from the China Postdoctoral Science Foundation (2025M770822) and the Postdoctoral Fellowship Program of China Postdoctoral Science Foundation (GZC20250553).

\item[Author contributions]
Zhen-Ze Li conceived the initial idea of optical crystal-field theory during the discussion with Hong-Bo Sun, Lei Wang, and Qi-Dai Chen. Zhen-Ze Li developed the analytical model. Zhan-Qi Qin and Zhen-Ze Li performed the numerical simulations. Zhan-Qi Qin, Ze-Zheng Li, Zhen-Ze Li and Run-Ze Guan carried out the experiments. Shu-Lang Lin, Na Chen and Hai Hu performed SHG and phase-contrast microscopy. Zhen-Ze Li, Zhan-Qi Qin, Ze-Zheng Li, Kun-Peng Chen, Wei Gong, Qi-Dai Chen, Lei Wang and Hong-Bo Sun analysed the data. Zhan-Qi Qin, Zhen-Ze Li and Ze-Zheng Li developed and improved the test system. Zhen-Ze Li, Qi-Dai Chen, Lei Wang and Hong-Bo Sun supervised the whole project. Zhen-Ze Li and Zhan-Qi Qin wrote the initial draft, and all authors contributed to the final paper.

\item[Competing financial interests]
The authors declare that they have no conflict of interest.
 
\item[Data availability] The data that support the findings of this study are available from the corresponding authors upon reasonable request.

\item[Code availability] The custom code and mathematical algorithm used to obtain the results within this paper are available from the corresponding authors upon reasonable request.

\item[Additional information]
Supplementary Information is available for this paper. Correspondence and requests for materials should be addressed to Zhen-Ze Li, Qi-Dai Chen, Lei Wang, or Hong-Bo Sun.
\end{addendum}

\nolinenumbers

\newpage

\noindent\textbf{References}
\vspace{0.4cm}
\bibliographystyle{naturemag}
\bibliography{sample}

\clearpage
\setcounter{figure}{0}
\renewcommand{\theHfigure}{ED.\arabic{figure}}
\captionsetup[figure]{name={Extended Data Fig.}}

\begin{figure}[!t]
    \centering  
    \includegraphics[width=0.69\textwidth,keepaspectratio]{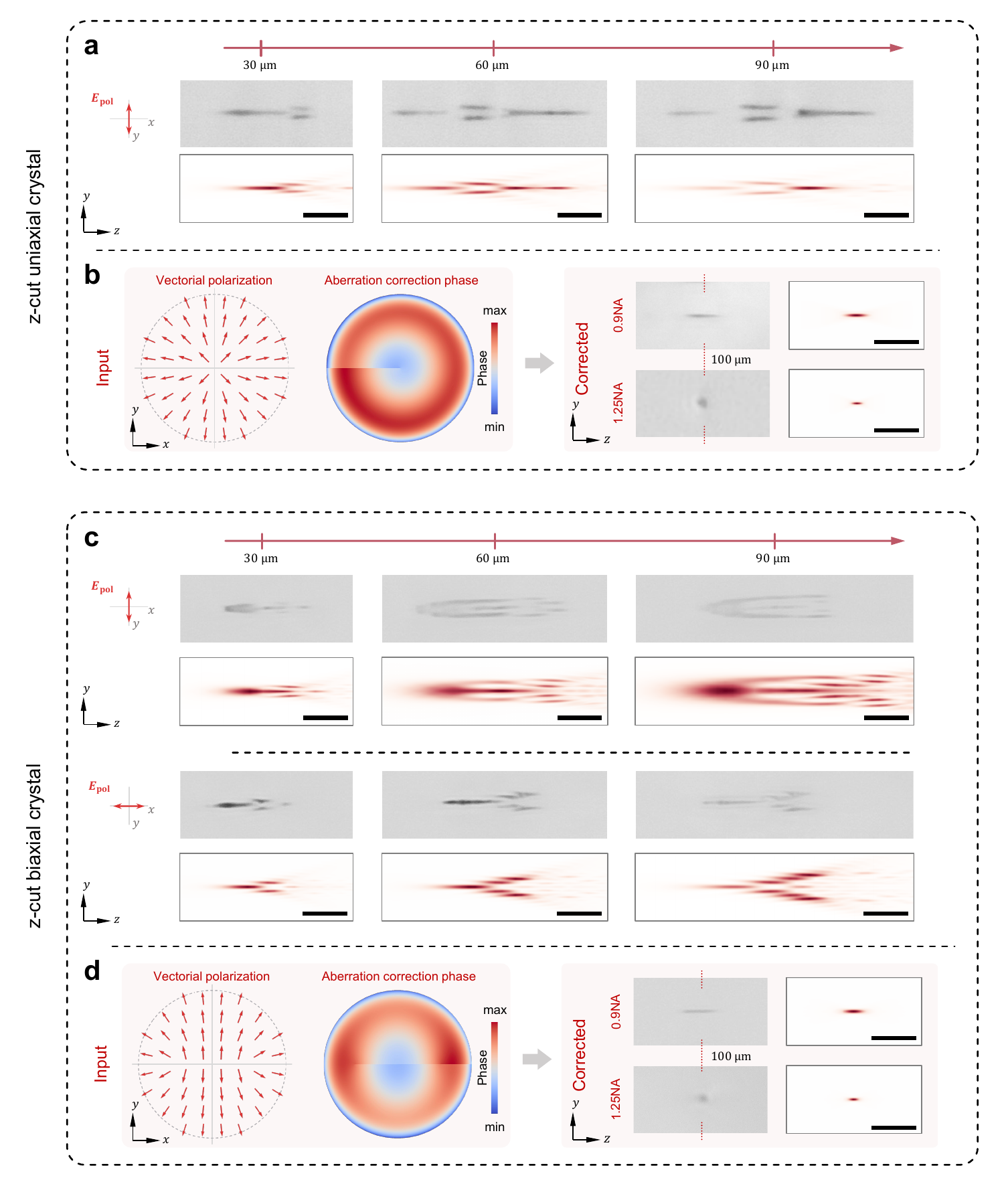}
    \caption{
    \textbf{Focal fields and laser-modified regions before and after aberration correction in z-cut uniaxial (LN) and biaxial (KTP) crystals.}
    \textbf{a}, \textbf{c} Side-view optical images of laser-modified regions and corresponding focal-field simulations before aberration correction, revealing depth-dependent focal splitting and distortion.
    The incident light was linearly polarized along $y$ for the uniaxial crystal (\textbf{a}) and along $y$ (top) or $x$ (bottom) for the biaxial crystal (\textbf{c}). Both crystals were z-cut, with $X\parallel x$, $Y\parallel y$ and $Z\parallel z$.
    \textbf{b}, \textbf{d} Joint polarization and phase correction in z-cut LN (\textbf{b}) and z-cut KTP (\textbf{d}).
    The left panels show the target vectorial polarization and phase distributions at the objective pupil (here illustrated for $\mathrm{NA}=0.9$).
    The right panels show side-view optical images of the laser-modified regions and corresponding focal-field simulations after aberration correction for $\mathrm{NA}=0.9$ (top) and $\mathrm{NA}=1.25$ (bottom).
    The labelled depths of 30, 60, 90 and $100~\mu\mathrm{m}$ denote the nominal focusing depths $d_0$. The actual focal positions are shifted owing to refraction at the crystal interface.
    Scale bars, $10~\mu\mathrm{m}$.
    }
    \label{fig:ED1}
\end{figure}

\begin{figure}[!t]
    \centering
    \includegraphics[width=0.69\linewidth,height=0.78\textheight,keepaspectratio]{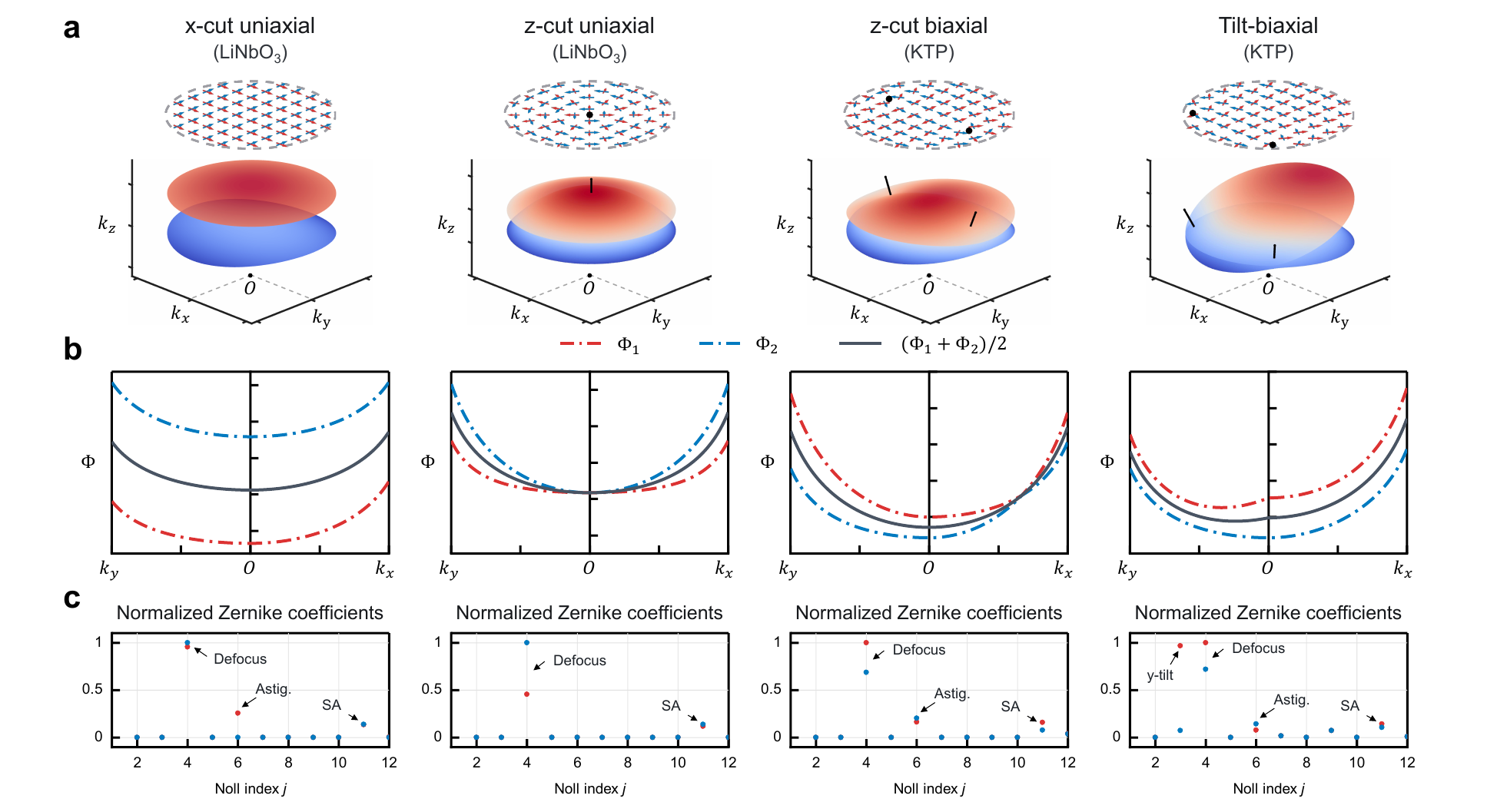}
    \caption{\textbf{Dispersion and dynamical-phase aberrations of two eigenmodes.} \textbf{a} Dispersion surfaces of the two eigenmodes and normalized projections of their eigenpolarization vectors onto the $k_x$--$k_y$ plane. Black lines and dots indicate the optic axes and their transverse projections, respectively. Red and blue arrows in \textbf{a}, curves in \textbf{b} and symbols in \textbf{c} denote modes 1 and 2, respectively. \textbf{b} Profiles of the dynamical-phase aberrations $\Phi_1$ and $\Phi_2$ along the $k_y$ and $k_x$ axes. The solid grey curve shows their mean value $(\Phi_1+\Phi_2)/2$. \textbf{c} Magnitudes of the Zernike coefficients of the two-dimensional phase distributions $\Phi_1$ and $\Phi_2$. In each column, both sets of coefficients are normalized to the largest magnitude. To highlight the effects of birefringence, we replaced each principal refractive index $n_i$ ($i=x,y,z$) with $\bar{n}+s(n_i-\bar{n})$, where $s=10$, thereby increasing the differences between the principal indices tenfold while preserving their mean $\bar{n}=(n_x+n_y+n_z)/3$.}
    \label{fig:ED2}
\end{figure}

\begin{figure}[!t]
    \centering 
    \includegraphics[width=0.69\textwidth,keepaspectratio]{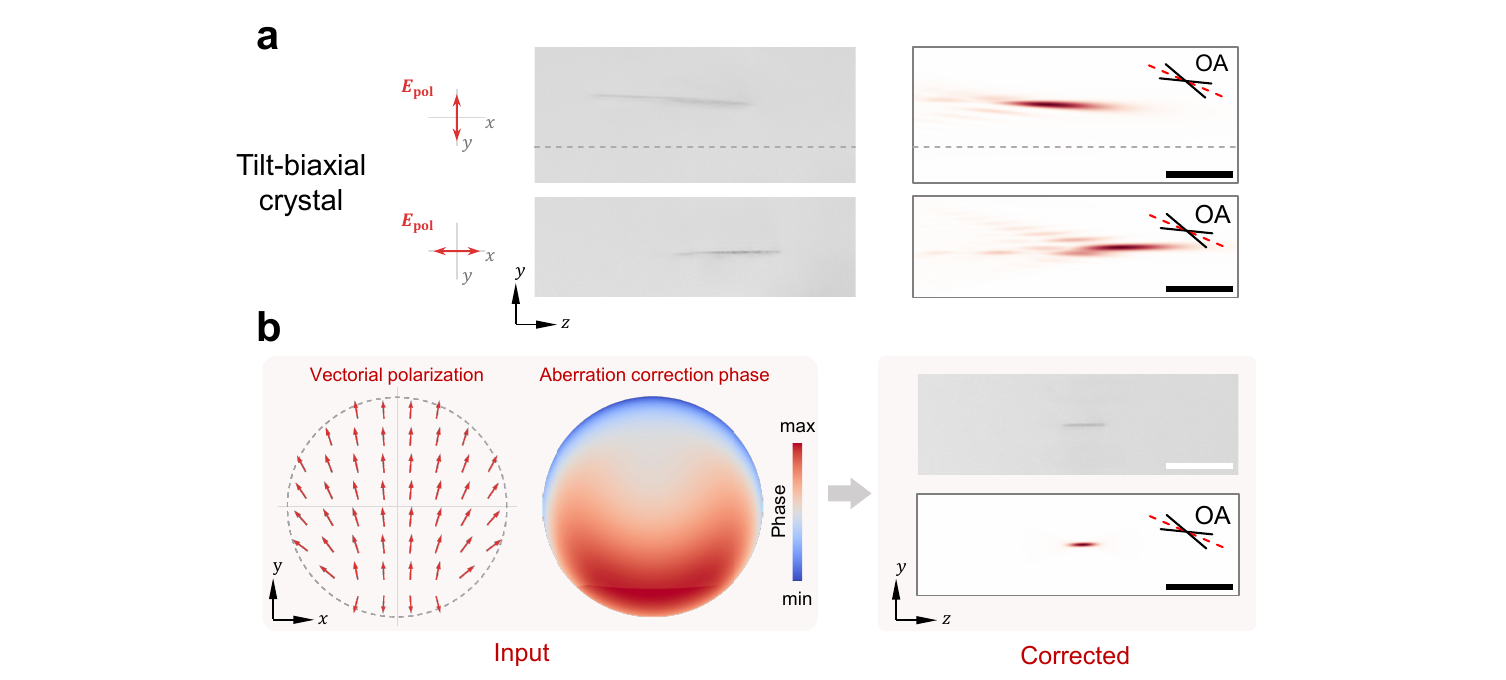}
    \caption{
    \textbf{Focal distortion and its correction in a tilted biaxial crystal.}
    \textbf{a} Side-view optical images of laser-modified regions (left) and corresponding focal-field simulations (right) before aberration correction.
    The incident light was linearly polarized along $y$ (top) or $x$ (bottom).
    Both polarization states give rise to pronounced focal distortion and displacement.
    The crystallographic $Z$-axis of KTP was tilted by $22.5^\circ$ relative to the focusing axis ($z$).
    In the insets, the red dashed line indicates the crystallographic $Z$-axis, and the black lines indicate the two optic axes.
    \textbf{b} Joint polarization and phase correction in the tilted KTP crystal.
    The left panels show the target vectorial polarization and phase distributions at the objective pupil (here illustrated for $\mathrm{NA}=0.9$).
    The right panels show a side-view optical image of the laser-modified region (top) and the corresponding focal-field simulation (bottom) after aberration correction.
    Experiments were performed at a nominal focusing depth of
    $d_0= 100~\mu\mathrm{m}$ using an objective with $\mathrm{NA}=0.9$.
    Scale bars, $10~\mu\mathrm{m}$.
    }
    \label{fig:ED3}
\end{figure}

\begin{figure}[!t]
    \centering
    \includegraphics[width=0.69\textwidth,keepaspectratio]{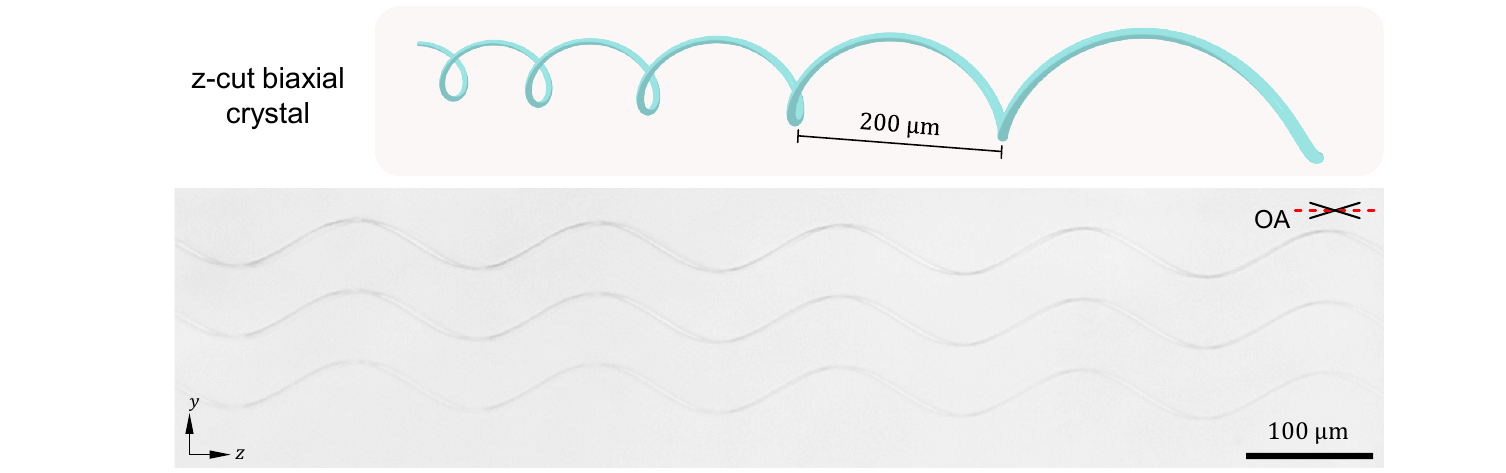}
    \caption{
    \textbf{Millimetre-scale laser fabrication in z-cut KTP.}
    Schematic of the helical writing trajectory (top) and side-view optical image of the fabricated array of helices (bottom).
    The helices were designed with a pitch of $200~\mu\mathrm{m}$ along the $z$-axis and inscribed using a water-immersion objective ($\mathrm{NA}=1.0$) with joint polarization and phase correction.
    Scale bar, $100~\mu\mathrm{m}$.
    }
    \label{fig:ED4}
\end{figure}

\begin{figure}[!t]
    \centering
    \includegraphics[width=0.69\textwidth,keepaspectratio]{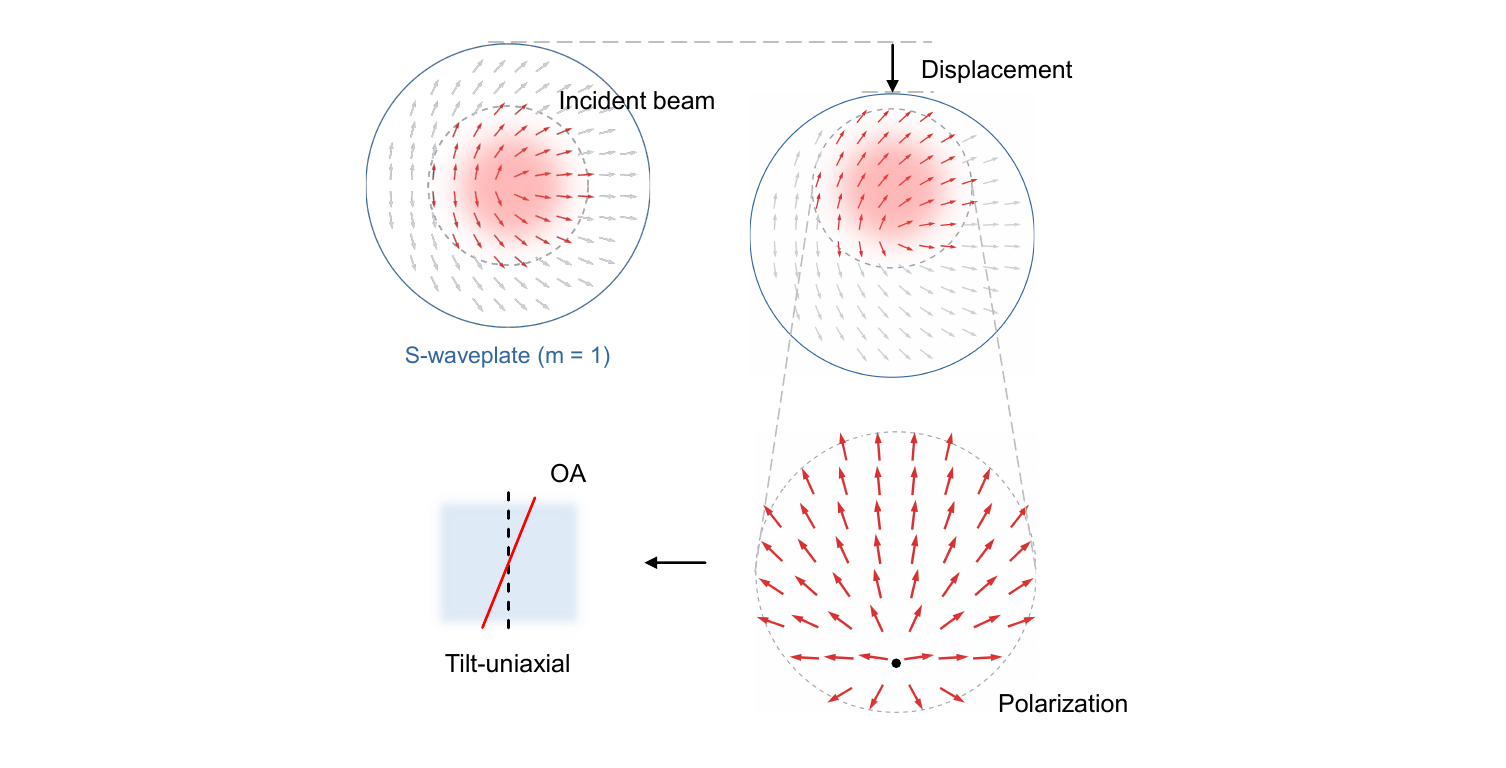}
    \caption{
    \textbf{Approximate generation of the input polarization distribution for a tilted uniaxial crystal.} When the optic axis (OA) of a uniaxial crystal is tilted relative to the focusing axis (bottom left), its projection in the pupil (black dot, bottom right) shifts away from the pupil centre. An $m=1$ S-waveplate is laterally translated relative to the incident beam (top left to top right) to align its centre with the projected optic axis, thereby approximating the required eigenpolarization distribution. The short arrows on the S-waveplate denote the local fast-axis orientations, and the red arrows in the bottom-right panel represent the local linear polarization directions.}
    \label{fig:ED5}
\end{figure}
\end{document}